\documentclass[sigplan,nonacm]{acmart}
\AtBeginDocument{%
  }

\setcopyright{acmlicensed}
\copyrightyear{2018}
\acmYear{2018}
\acmDOI{XXXXXXX.XXXXXXX}
\acmConference[Conference acronym 'XX]{Make sure to enter the correct
  conference title from your rights confirmation email}{June 03--05,
  2018}{Woodstock, NY}
\acmISBN{978-1-4503-XXXX-X/2018/06}

\newcommand{\coolname}[1]{\textsc{Xstacy}}

\newcommand{\func}[1]{Functionality}
\newcommand{\prot}[1]{Capability Retrofitting}
\newcommand{\cost}[1]{Architectural Friction}

\usepackage{pgfplots}
\usepackage{listings}
\pgfplotsset{compat=1.18}
\usetikzlibrary{arrows.meta,positioning,calc}
\definecolor{barlifter}{RGB}{76,114,176}
\definecolor{barreconlifter}{RGB}{166,86,40}
\definecolor{barrecon}{RGB}{221,132,82}
\definecolor{barabi}{RGB}{140,140,140}
\definecolor{barabireg}{RGB}{70,70,70}
\definecolor{barnative}{RGB}{76,175,80}
\definecolor{barflat}{RGB}{66,133,244}
\definecolor{barxstacy}{RGB}{219,68,55}
\begin{document}
\setlength{\emergencystretch}{2em}%

\title{%
Retrofitting CHERI Pure-Capability Hardware Security to Legacy x86-64 Binaries}
\author{Po-An Chen}
\email{poanc@uci.edu}
\orcid{0009-0006-9859-7096}
\affiliation{%
  \institution{University of California, Irvine}
  \city{Irvine}
  \state{California}
  \country{USA}
}

\author{Michael Franz}
\email{franz@uci.edu}
\orcid{0000-0001-5911-2275}
\affiliation{%
  \institution{University of California, Irvine}
  \city{Irvine}
  \state{California}
  \country{USA}
}

\begin{abstract}

A lot of the world's critical infrastructure runs on legacy software binaries that can no longer be properly maintained. Replacing such legacy systems with new software created from scratch requires significant time and effort. In the meantime, the affected systems are vulnerable to exploitation while a lack of alternatives typically makes the continued use of the legacy software unavoidable even if known bugs are present.

In this paper, we present \coolname{}, the first system that retrofits security to legacy binaries by cross-compiling them to a modern instruction set architecture (ISA) with native hardware support for spatial and temporal memory safety. In particular, our system takes legacy x86-64 ELF binaries and cross-compiles them to CHERI-RISC-V  and Arm Morello. In the process, any low-level memory access bugs present in the original program will be preserved in the translated program, but the added memory protections of our target hardware trap or contain their exploitation.

Porting software onto CHERI has typically required source-level programmer decisions to explicitly deploy memory capability constructs. Our approach instead uses a target-agnostic capability-recovery method that operates at the LLVM IR level and is compatible with stock CHERI LLVM backends. \coolname{} uses this technique on LLVM IR that was recovered by binary lifting, but the general approach may also be beneficial when source code is available.

Our prototype translates stripped x86-64 binaries to CHERI-RISC-V and Arm Morello executables, automatically retrofitting hardware-protected memory capabilities, while incurring a $2.39\times$ geomean runtime overhead over the underlying recompilation framework on physical prototype CHERI Arm Morello hardware.
This makes \coolname{} a viable path to creating ``drop-in'' alternatives for vulnerable legacy binaries until a full replacement system can be created from scratch.

Our paper provides insights to three questions: (1) Is it feasible to translate unsafe memory operations into hardware-protected pure-capability CHERI semantics? Yes! (2) What information needs to be recovered, and how? And (3) What gap remains between capabilities automatically created in this manner vs. source-level constructs explicitly specified by a programmer.

\end{abstract}

\maketitle

\section{Introduction}
\label{sec:intro}
While a lot of attention is given to modern memory-safe languages and systems, existing public and private infrastructure often runs on old software binaries that aren't being updated. 
Often enough, such legacy binaries can no longer be recreated from source code because parts of the original build pipeline or fragments of the source have gone missing. Rewriting such software from scratch takes time, and until this is done, the users typically have no alternative other than to continue using the old binaries even if they might contain exploitable bugs such as low level memory errors which still account for a significant portion of software vulnerabilities.

Conversely, when creating modern software from scratch, a rich toolbox of defense techniques is available to the software developer, ranging from software techniques such as control-flow integrity (CFI)~\cite{cfi,cficlang}, spatial enforcement using fat pointers~\cite{ccured}, compile-time bounds tracking (SoftBound)~\cite{softbound}, and red-zone sanitizers (AddressSanitizer)~\cite{asan}.
Hardware-supported techniques go one step further by placing enforcement out of software's reach altogether. 
For example, Capability Hardware Enhanced RISC Instructions (CHERI)~\cite{cheri,cheriv9} replaces raw pointers with unforgeable, hardware-managed capabilities. In a CHERI ``pure-capability'' environment, every load and store is bounds- and tag-checked directly in hardware, leaving no software checkpoints for an attacker to bypass.

In this paper, we investigate how to automatically retrofit hardware-protected pure-capability CHERI support to existing legacy binaries. This is not a simple problem and it turned out to be even more difficult than we expected. We are happy to report that we have created what we believe to be the first fully automatic cross-compiler that takes x86-64 executables without symbolic information (``stripped binaries'') and translates them into executables for the pure-capability CHERI-RISC-V and CHERI Arm Morello architectures. Unlike dynamic emulation of x86 on non-x86 hosts, which keeps the guest program under ambient authority so its memory accesses are never capability-checked, our output is a statically-produced binary that executes natively as CHERI-checked code from its first instruction, with no translation or interpretation layer running beneath it.

Our current prototype scales to large, real-world programs with the exception of multithreaded binaries due to the difficulty~\cite{TanEmulation} of mapping x86-64's strongly ordered memory model onto the memory models of our target architectures. This gap could be bridged by inserting fences~\cite{lasagne,risotto,arancini2026}, albeit at a performance penalty. We expect that this problem will disappear on its own due to the emergence of custom AArch64/RISC-V chip implementations~\cite{tosting,corbet2024tso,apple-rosetta-tso,ztso} that support optional or switchable Total Store Order (TSO) memory model variants that mimic x86 memory semantics directly in hardware.

Our paper makes the following contributions:
\begin{itemize}
  \item We present a binary-to-binary x86-64 ELF to standalone native pure-capability CHERI cross-compiler that doesn't require emulation or dynamic translation at runtime.

  \item Our reusable, target-agnostic capability recovery is
 compatible with stock, unmodified CHERI backends, supporting two ISAs, CHERI-RISC-V  and Arm Morello.

  \item When translating input binaries that contain low-level memory errors (such as out-of-bounds array accesses), these errors are preserved in the output binary, but by leveraging the added protections of our target hardware, we can trap or contain their exploitation (\ref{sec:eval:protection}).

  \item We present a comprehensive analysis discussing the extent of the resulting protection, how much further this could be pushed with additional analysis, and the remaining gap compared to programmer-specified native pure-capability source-level constructs.

  \item We evaluate our implementation on physical prototype Arm Morello hardware.

\end{itemize}

\section{Background and Related Work}
\label{sec:background}

Recent memory-safety research has developed multiple strong software defenses~\cite{cfi,cficlang,cet,ccured,softbound,asan}, yet a shared design limitation of such software approach is that the enforcement
lives on the same space they are trying to protect. Consequently, sufficiently powerful attacker can bypass them~\cite{cfg_bypass,cfigadgets,coop,rop_revival}.
Hardware-enforced defenses offer a different class of protection by placing enforcement out of software's reach. For example, Pointer Authentication (PAC)~\cite{pac}
embeds authentication signatures into pointers for pointer integrity;
and Arm's Memory Tagging Extension (MTE)~\cite{armmte19} adopts a probabilistic approach and associate a 4-bit tag with every 16-byte aligned memory.
Both designs repurpose the unused bits of a 64-bit pointer on an AArch64 system without changing the original pointer width, alignments, and memory layouts on the existing application binary interfaces (ABIs). Hence, both designs can integrate seamlessly into existing AArch64  software ecosystems without requiring source-level refactoring or ABI migrations. 
The downside of such convenience is that they operate on a constrained bit budget. 
Recent microarchitectural studies have shown that side channels attacks can still leak allocation tags~\cite{tiktag24} and brute-force valid PAC signatures~\cite{pacman22}.
CHERI introduces a fundamentally redesigned capability architecture that delivers deterministic, hardware-enforced spatial and temporal safety.

\subsection{The CHERI Capability Model}
\label{sec:bg:cheri}

CHERI~\cite{cheri,cheriv9} replaces raw pointers with capabilities (128 bits on 64-bit platforms and 64 bits on 32-bit platforms),  and bundles an address with a pair of base/top bounds and a permission mask, plus a 1-bit validity tag. In a pure-capability environment, every pointer is a capability. The hardware automatically verifies the tag, bounds, permissions, and sealing state of a capability on every memory access before the instruction commits. If any check fails, a capability exception would be raised, and the access would be aborted. 
As presented in Fig.~\ref{fig:capexample}, \texttt{*buf} is bounded to 16 bytes, writing beyond size \texttt{n=16} would immediately trigger a hardware exception.

Capabilities are strictly monotonic, and live inside special registers or in memory.  There are no instructions to forge a valid capability out of raw integers or arbitrary data as capabilities can only be derived from a valid parent capability through special capability instructions. Authority remains non-increasing throughout a system's lifetime, and no instruction can increase a capability's bounds and permissions relative to the parent. The moment a capability's in-memory representation is overwritten by non-capability instructions (such as a regular store, modifying address bytes directly, or altering the provenance data) the hardware automatically clears its tag, making it permanently invalid. Even if an attacker constructs a well-structured 16-byte object that perfectly mirrors a valid capability's address and provenance data, the missing tag outside addressable memory would prevent its attempt for memory access. Because these checks are implemented in hardware, and the validity tag stays outside addressable memory, there are no software checkpoints or inline metadata for an attacker to bypass or meddle with.

CHERI currently targets two primary instruction set architectures (ISAs), CHERI-RISC-V, Arm Morello~\cite{morello}, and an additional IoT-focused CHERIoT~\cite{cheriot23}, with applications extending from embedded devices towards server infrastructures~\cite{cherialliance_standardisation25}.
However, the server tier was dominated by x86 in the past two decades, leaving behind numerous legacy commercial off-the-shelf (COTS) x86 binaries that lack source code, build scripts, or active toolchains.
Adopting CHERI across this ecosystem is notoriously difficult because CHERI's capability design disrupts ABI layouts since the pointer width is now doubled, and their strict hardware provenance causes immediate faults on common, non-compliant pointer idioms.
Even when source code is available, porting software requires extensive manual refactoring alongside resolving obsolete or incompatible legacy build chains ~\cite{bitingcheri25}. For closed-source software, unmaintained services, and third-party binaries in critical infrastructures, this architectural barrier becomes a greater blocker.
Consequently, there is an urgent need to bring these binaries and services to CHERI-RISC-V and Morello.

\subsection{Related Work}
\label{sec:background:relatedwork}
Multiple lines of research and industry efforts have attempted to bring existing software onto a safer execution environment without doing a full source code rewrite.
The primary CHERI Clang/LLVM toolchain~\cite{beyondpdp11, cheriabi} is designed to compile standard C programs into pure-capability binaries.
However, non-compliant legacy idioms such as untyped pointer arithmetic can trigger immediate runtime faults, demanding non-trivial manual refactoring. C2Rust~\cite{c2rust} ``transpiles'' legacy C code to Rust rather than relying on hardware, and produce code wrapped in \texttt{unsafe} blocks with raw pointers; Laertes~\cite{laertes} then rewrites a subset of these raw pointers into a safe reference using a borrow checker.
Crucially, these compiler-driven strategies still require complete source trees and compatible toolchain.

CHERI also offers a hybrid ABI.
Under hybrid-capability, regular 64-bit pointers are permitted, and only explicit objects are capabilities. Pointer loads and stores are authorized by an ambient Default Data Capability (DDC),
and instruction fetches are checked against the Program Counter Capability (PCC), so non-CHERI-aware code runs. 
While this hybrid design does not natively support legacy x86 binaries, it lowers the bar for cross-architecture binary translators (e.g., x86-to-RISC-V or x86-to-Morello) to target CHERI platforms. 
However, the DDC bound for legacy pointers is loose. Looking back to Fig.~\ref{fig:capexample}, only a major overflow with a large \texttt{n} that tries to run off the heap into sections outside the DDC bound would raise a hardware exception; whereas a precise overflow with \texttt{n=24} can silently spill 8 bytes past the 16-byte \texttt{buf} into the neighbor object and overwrite \texttt{adj}.
An alternative hardware approach, 
CHERI-Lite~\cite{cherilite25} lowers the deployment bar by keeping pointers 64 bits wide, and packing a compact CHERI-like permission into unused pointer bits to avoid disrupting the existing ABI, and in exchange forgoes bounds checking on pointers; its stated goal is to prevent attackers from fabricating pointers rather than to bound each object.
As of today, the migration to CHERI ``pure-capability'' has mostly been a source-to-binary game.

\subsection{Binary Recompilation}
\label{sec:bg:recompilation}
Binary recompilation offers a way out of this predicament. By disassembling machine code, reconstructing control-flow graphs (CFGs), and lifting instructions into a compiler intermediate representation (IR) such as LLVM IR, recompilers provide the opportunity to optimize performance and apply security features to continue maintaining legacy software lacking source code or supporting toolchains.
Frameworks such as SecondWrite~\cite{secondwrite} and BinRec~\cite{binrec} support same-ISA x86 recompilation; McSema~\cite{mcsema,mcsema_repo} further supports lifting across multiple source ISAs and host platforms.

\begin{figure}[t]
    \centering
    \includegraphics[width=0.9\linewidth]{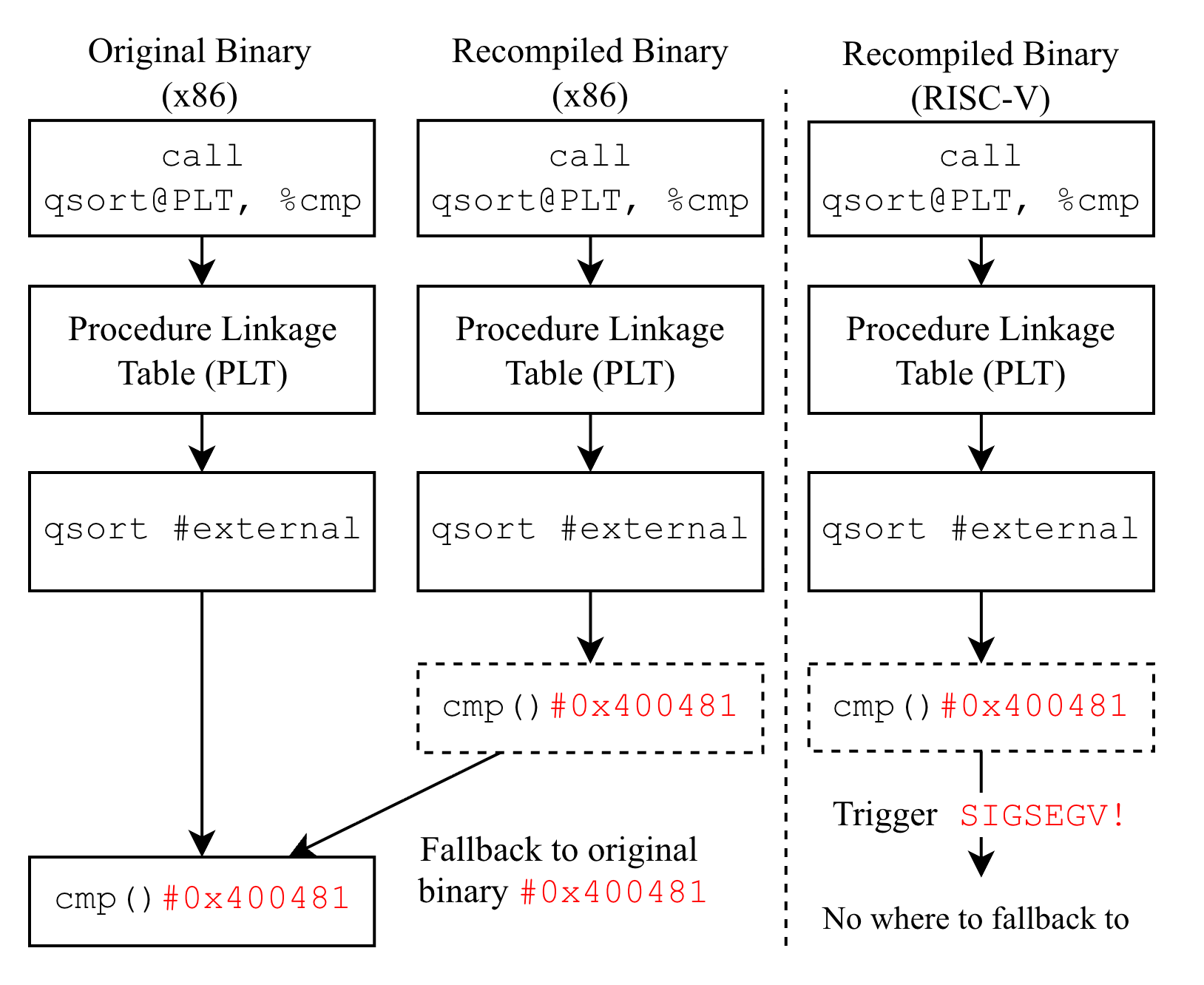}
    \caption{\textbf{Cross-ISA execution has no native fallback.} 
    Same-ISA (x86-to-x86) recompilation can fall back to host execution when hitting a un-lifted address (e.g., hardcoded comparator at \texttt{0x400481} in the original binary passed to \texttt{qsort@PLT}). Cross-ISA (x86-to-RISC-V) has no such fallback to the original host and would crash with \texttt{SIGSEGV}.}
    \label{fig:cross_isa_fallback}
\end{figure}

However, recovering program semantics from stripped, type-erased binaries is inherently difficult, and often falls short of downstream compiler requirements~\cite{sok}, echoing longstanding undecidability results for aliasing analysis in general~\cite{landi92,ramalingam94}. For example, distinguishing interleaved code from data often relies on heuristics, and a misidentification such as missing an indirect comparator callback passed to \texttt{qsort@PLT} can lead to runtime crash.
To eliminate such risks, same-ISA recompilers can embed the original binary and let the execution fall back to it when encountering an unlifted path; dynamic binary translators such as Rosetta~2~\cite{rosetta2} instead interpret or just-in-time (JIT) compile code on the fly at the cost of runtime overhead.
Yet this bottleneck is even more pronounced in a cross-ISA setting. As illustrated in Fig.~\ref{fig:cross_isa_fallback}, 
cross-ISA frameworks lack the source ISA environment to host the embedded original binary, leaving the recovered binary nowhere to fallback to.
Techniques such as superset disassembly and Mirrorball~\cite{bauman18superset,mirrorball} solves this by over-approximating the CFG, treating every byte offset as potential valid instruction start. This guarantees that all possible branch and execution paths are lifted without requiring dynamic fallbacks.
Yet even though existing cross-ISA recompilers have the potential to bring x86 binaries to RISC-V and Arm Morello, they can only run under CHERI's hybrid-capability ABI. The CHERI pure-capability remains unreachable. Tab.~\ref{tab:landscape} shows a comparison of existing related work.

\begin{table*}[t]
\centering
\footnotesize
\setlength{\tabcolsep}{12pt}
\caption{Where each line of work stops. \coolname{} is the only row that needs no source
and uses the full pure-capability model; ~\ref{sec:eval:protection} quantifies
a residual granularity gap against native CHERI.}
\label{tab:landscape}

\begin{tabular}{@{}p{5cm}p{1.8cm}p{3.3cm}p{5cm}@{}}
\toprule
\textbf{Approach} & \textbf{Needs source?} & \textbf{Capability model} & \textbf{Protection achieved} \\
\midrule
Source CHERI ports~\cite{cheriabi,beyondpdp11} & Yes & Pure-capability & Complete and full capability model \\[3pt]
CHERI-Lite~\cite{cherilite25} & No & Compact capability & Prevents pointer fabrication; no bounds checking on pointers \\[3pt]
Cross-ISA recompilers running under CHERI hybrid ABI & No & Hybrid-capability & Ambient DDC and PCC bounds only, no per-pointer capabilities \\[3pt]
\coolname{} (this work) & No & Pure-capability & Object-bounded at coarser granularity (\ref{sec:eval:protection})\\
\bottomrule
\end{tabular}
\end{table*}

\section{Problem and Difficulty}
\label{sec:problem}

The defining difficulty of binary-to-binary CHERI recompilation is not shared by source-level porting. A compiler working with source code ``knows'' which values are pointers, the size and layout of every object a pointer may address, and how every value crosses function boundaries.
In a compiled x86 binary, types are erased, bounds and permission simply don't exist. \coolname{} must recover this information and intent, and bridge the difference between x86 and CHERI capability semantics.

\begin{figure}[t]
\centering
\sffamily\footnotesize
    \includegraphics[width=0.9\linewidth]{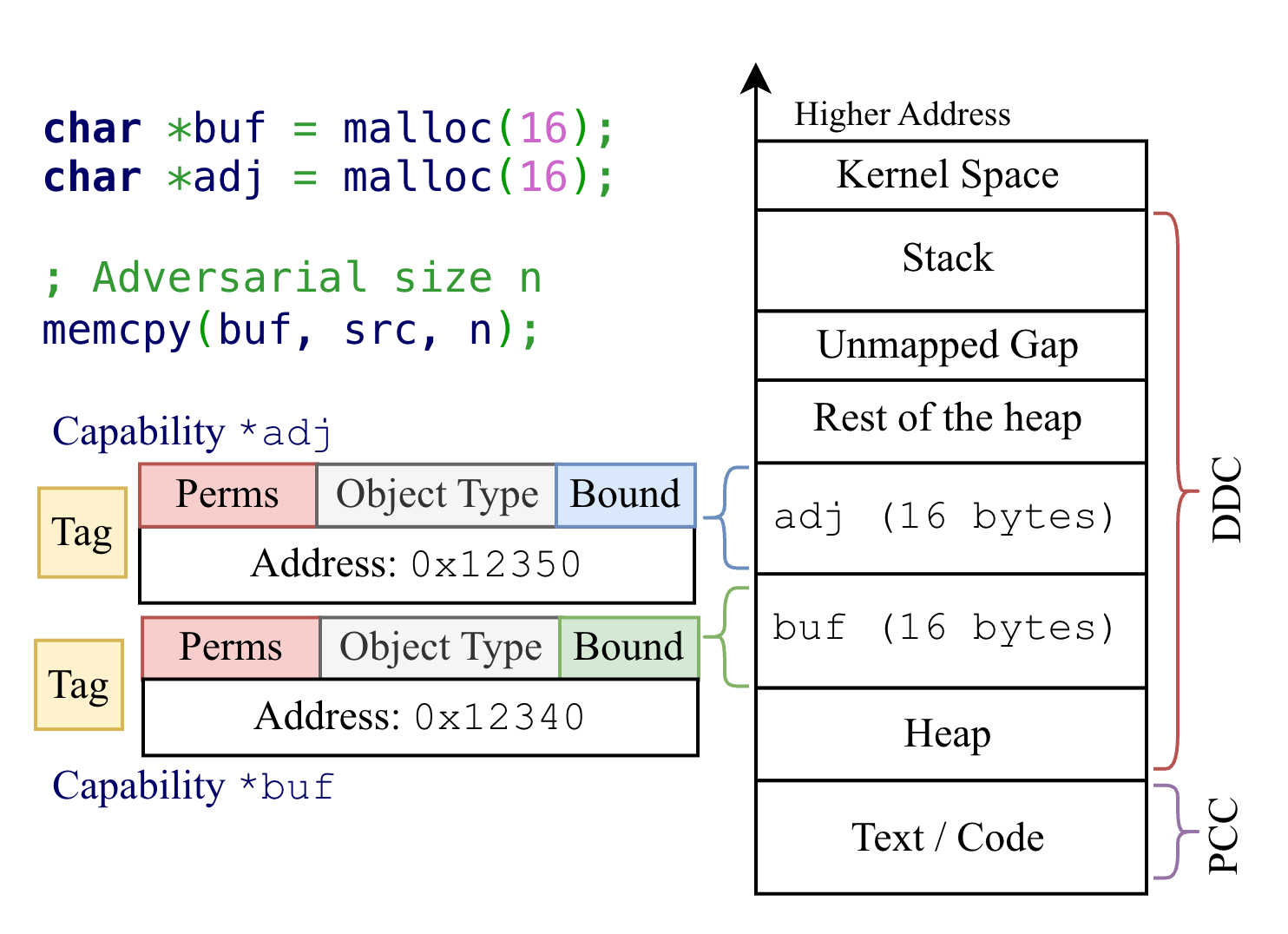}
    \caption{\textbf{CHERI Pure-Capability}: In pure-capability ABI, every access to memory is checked and bounded.
    Pure-capability's \texttt{buf} carries an exact 16-byte bound, so the hardware can trap an overflow.
    In hybrid-capability ABI, \texttt{buf} is a legacy pointer guarded only by the ambient DDC rather than object-specific bounds, so only major overflows that go beyond DDC can be detected. }
\label{fig:capexample}
\end{figure}

\subsection{Pointer vs.\ Integer}
\label{sec:problem:vssource}
A stripped x86-64 binary represents pointers and integers identically in
\texttt{i64} form, and pointer/integer arithmetic shares the same set of instructions.
There exists extensive research in this area but the fundamental pointer vs.\ integer problem remains.
Consider the sequence of assignments: $$v \leftarrow f(); \ \ \  v' \leftarrow v + 8;$$
Neither the ``add'' instruction nor any local context can be inferred to tell the types of $v$ and $v'$. 
The operation could represent a struct field access, where $v'$ must inherit capability provenance, or plain scalar arithmetic, such as an array index calculation or counter increment, where neither value is a capability. 

Preserving what the identification found is a second problem.
For some cases we can
retype $v'$ into capability once we see a \texttt{load}, forward-propagate from each confirmed
point and rewrite every pointer arithmetic an identified pointer operates into a capability derivation instruction. However such def-use relation can break easily because x86 reuses the same set of registers for both pointer and integer arithmetic; indirect calls and untracked callee boundaries can also break the relation (discussed in~\ref{sec:phases:reconstruction}, evaluated in~\ref{sec:eval:perf}).

\subsection{Capability Scaling}
\label{sec:problem:cheri}
A CHERI capability is 16 bytes, whereas x86-64 pointers are 8 bytes wide. Compiling from source gives compiler the freedom
to generate memory layouts, compute object sizes, paddings and field alignments from a fresh start.
Working off a recovered x86-64 binary, \coolname{} has to make room for 16-byte capabilities inside a memory image that was laid out for 8-byte pointers. While the ideal approach is to update every pointer object so each pointer field gets a 16-byte slot, it would make layout correctness contingent on complete and perfect type recovery.
Consider a structure S defined with fields %
\texttt{\{int a; void* p; int b;\};}
With alignments, this structure occupies 24~bytes on x86-64, placing \texttt{b} at offset~16, yet a native CHERI compiler would generate a 48-byte layout and put \texttt{p} at offset~16 and \texttt{b} at offset~32. On one hand, reproducing that re-layout from a binary would require identifying and updating every immediate displacement that accesses \texttt{b}, and a single mis-classification of \texttt{a} as a pointer would shift \texttt{p} and \texttt{b} and corrupt the whole struct. On the other hand, a genuine capability misclassified and stored into an unexpanded path would have its metadata truncated.
\coolname{} thus has to solve this without depending on complete type recovery. On one hand, if we want to re-scale sizes to comprehend the larger capability, how to fit 16-byte capabilities where other places of the binary expects an 8-byte pointer due to existing code already hard-coded a fixed offset? On the other hand, if we keep the original 8-byte width, where do a capability's bounds and permissions live? \coolname{}'s approach is later discussed in ~\ref{sec:design:cap_scale}.

\subsection{Recovering Capability Provenance Data}
\label{sec:problem:capmeta}
CHERI pure-capability requires every memory access to have the correct bound, permissions, and valid tag; and x86 has none of these.
Take bounds for example. A native CHERI compiler assigns precise bounds at object allocations reading off the source code, yet \coolname{} has to recover this information and intent to approximate a best-effort bound. If bounds were set too loosely (e.g., hybrid-capability's DDC spans the entire user address space), then an overflow could not be detected; if bounds were set too tight (e.g., restricting a pointer when it indexes an array), then legitimate memory accesses would fault and the execution would break, discussed in~\ref{sec:eval:protection}.

\subsection{X86, CHERI-RISC-V, and Morello Divergence}
\label{sec:problem:machines}
Since x86, RISC-V, and Arm Morello are fundamentally different ISAs, \coolname{} must bridge differences across register file, execution mode, calling convention, and memory model. An example of such is discussed in~\ref{sec:phases:codegen}.
Moreover, x86 allows arbitrary integer-to-pointer casting, untyped pointer arithmetic, and unchecked memory spills, yet pure-capability CHERI does not.
\coolname{} therefore has to recover the pointer intents and transform unchecked operations into hardware-authorized capabilities, more in \ref{sec:phases:cherify}.

\section{Design and Implementation}
\label{sec:design}
\label{sec:phases}

\begin{figure}[t]
\centering
    \includegraphics[width=0.9\linewidth]{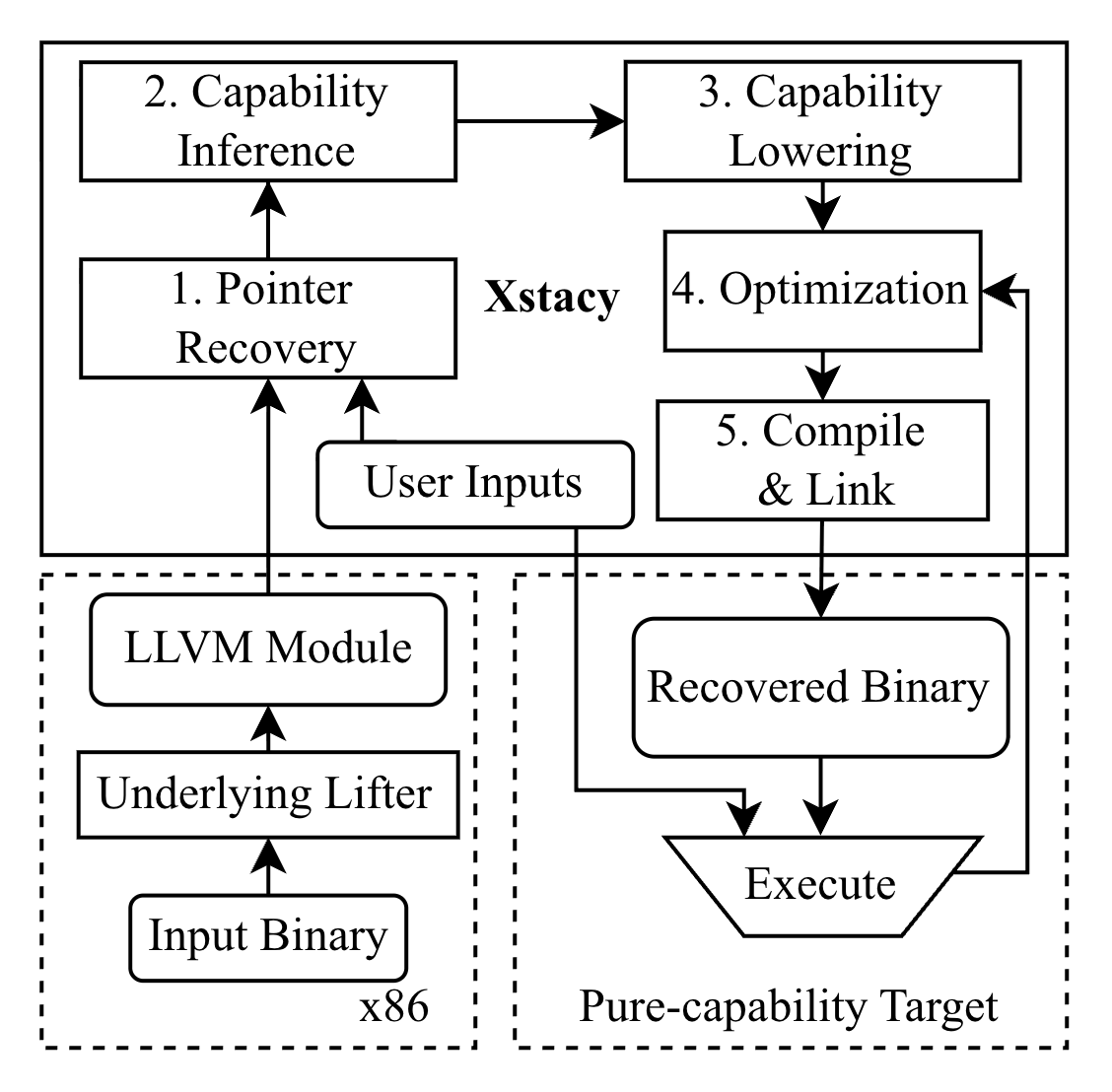}
    \caption{\coolname{} consumes lifted LLVM module from x86 ELF and retargets to pure-capability CHERI-RISC-V and Morello through five phases.}
\label{fig:pipeline}
\end{figure}
\definecolor{irbg}{HTML}{F8F9FA}
\definecolor{irborder}{HTML}{CFD8DC}
\definecolor{headbg}{HTML}{ECEFF1}
\definecolor{codebold}{HTML}{000000}
\definecolor{commentgray}{HTML}{546E7A}
\begin{figure*}[t]
\centering
    \includegraphics[width=0.9\linewidth]{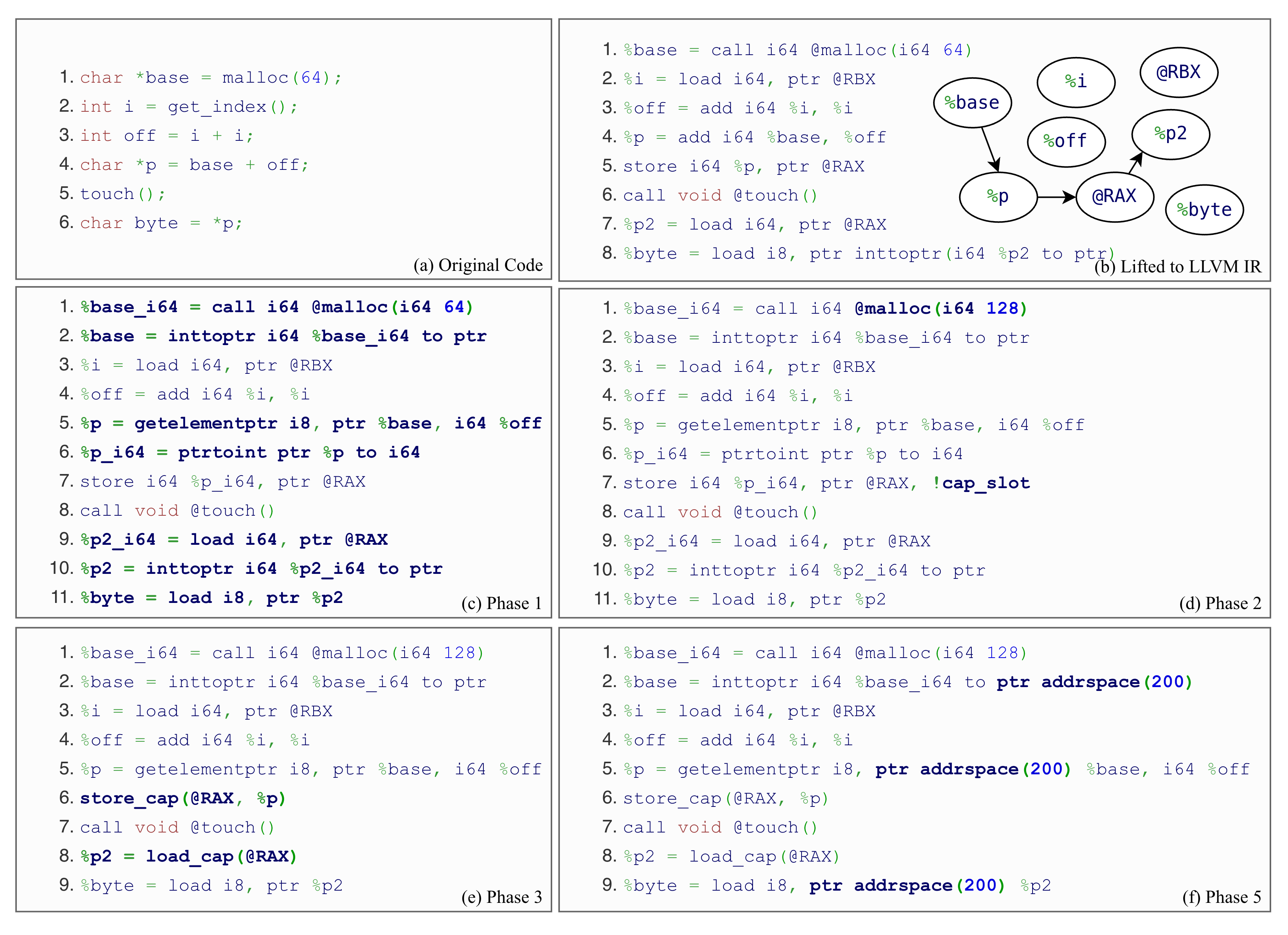}
\caption{The running example's IR across each phase; \textbf{bold} marks each phase's edits as untyped values evolve into CHERI capabilities.
The provided example and all IRs have been extensively simplified for readability.}
\label{fig:ir_evolution}
\end{figure*}

\coolname{} consumes the LLVM IR module provided by Mirrorball~\cite{mirrorball} and re-targets it to both CHERI-RISC-V and Arm Morello pure-capability in five phases. We choose Mirrorball because its superset approach provides an over-approximation of the binary. Such approach frees the recompilation from falling back to the original architecture when encounter unseen code paths, making it more friendly for downstream cross-ISA recompilation work.
Fig.~\ref{fig:pipeline} gives the overall flow. The recovered binaries are native to CHERI and requires no additional dynamic translators or emulators. 
For better readability, Fig.~\ref{fig:ir_evolution} provides a walk-through example of how the IR evolves in each phase.

\subsection{Phase 1: Pointer Recovery}
\label{sec:phases:ptrrecover}

The first step is to identify which values are pointers,
and where each pointer comes from. \coolname{} currently adopted a combination of dynamic tracing and static propagation. We emphasize that this dynamic profiling serves as a source of information rather than a correctness dependency, untraced pointers or unexercised execution paths would not hinder \coolname{}'s functionality, later discussed in \ref{sec:eval:functional}.

\paragraph{Dynamic pointer identification}
\coolname{}'s pointer identification (1) annotates site identifiers on candidate
integer-pointer instructions; (2) inserts runtime hooks, compiles the LLVM module and runs the
recovered x86 binary on user-provided inputs, logging which values are actually used as load/store addresses; and (3)
marks the confirmed sites and symbolizes confirmed absolute addresses inside the embedded image so
baked-in addresses become relocatable. This allows us to build a def-use chain to understand where each of the identified pointers originate from.
The input selection is later discussed in~\ref{sec:eval:setup}.

Consider Fig.~\ref{fig:ir_evolution} block (b), a lifted LLVM IR module recovered from the C code in block (a). 
At runtime the inserted hooks build a graph and connect \texttt{\%p} to \texttt{\%base}; and the \texttt{store}/\texttt{load} connects \texttt{\%p2} to whatever is currently tracked at \texttt{@RAX}. 
The \texttt{@RAX} is an emulated register created by the underlying lifter\cite{mirrorball} to model the physical x86 \texttt{rax} register.
Since \texttt{rax} is a caller-saved register, 
whether or not the \texttt{touch()} function modifies \texttt{@RAX} can only be confirmed by runtime execution rather than static analysis.
In this particular example,  \texttt{@RAX} is unchanged and \texttt{\%p2} reads back exactly what \texttt{\%p} left there, so we can connect the flow from \texttt{\%p} to \texttt{\%p2} via \texttt{@RAX}. At the end we form a graph shown in block (b).

\paragraph{Propagation and IR retyping}

Next \coolname{} builds a lattice and propagates the per-site observation into a program-wide retyping by (1) transforming pointer-arithmetic \texttt{add}s into \texttt{getelementptr}s (GEPs); and (2) casting loads, stores, PHIs, parameters, and returns into \texttt{ptr}. Pipelines after this phase can now see pointers instead of untyped words.

The \texttt{load} in Fig.~\ref{fig:ir_evolution} block (c) line 11 produces a ``confirmation'' that \texttt{\%p2} is a real memory address, so we propagate the result back to \texttt{\%p} and \texttt{\%base};
line 2, 5, and 10 now show that \texttt{\%base},
\texttt{\%p}, and \texttt{\%p2} become \texttt{ptr}, and the \texttt{add} in line 5 is now turned into a \texttt{getelementptr}. 

\subsection{Phase 2: Capability Inference}
\label{sec:phases:capinfer}

The second phase solves the layout problem. A CHERI capability occupies 16 bytes, while the LLVM module \coolname{} works off of retains an x86-64 layout built for 8-byte pointers.

\paragraph{Capability Scaling.}
\label{sec:design:cap_scale}

Selectively widening only the identified pointer slots should be ideal, yet it would make layout correctness contingent on complete type recovery.
To eliminate this dependency, \coolname{} widens uniformly. (1) 
We double the allocated size of every integer-, vector-, and pointer-typed stack slot, regardless of whether pointer analysis classifies it as holding a capability. 
(2) We intercept calls to known heap allocators (\texttt{malloc}, \texttt{calloc}, \texttt{realloc}, etc.)\ and double the requested sizes.
This uniform widening sets \coolname{} free from relying on a complete pointer type recovery, and how the doubled space is used depends on the object. Continue with the structure \texttt{S} example from~\ref{sec:problem:cheri}.
For each single \texttt{S}, \coolname{} allocates 48 bytes instead of 24, yet \texttt{a} stays at offset~0, \texttt{p} at offset~8, and \texttt{b} at offset~16, exactly as on x86, and the extra 24-byte padding follows the object. Because the padding is appended at the end rather than between fields, the lifted code that accesses the object needs no change.
For an array of $n$ structures \texttt{S}, the x86 program calls \texttt{malloc(24}$n$\texttt{)} and reaches \texttt{arr[i].p} at \texttt{base}$\,+\,24i+8$. \coolname{} turns the call into \texttt{malloc(48}$n$\texttt{)} but leaves the index arithmetic untouched, so \texttt{arr[i].p} is still at \texttt{base}$\,+\,24i+8$ and the extra $24n$ bytes lie after the last element.
The doubled space comes into play for an array of pointers. For an array \texttt{arr[n]} of pointers to \texttt{S}, the x86 program calls \texttt{malloc(8}$n$\texttt{)} and reaches \texttt{arr[i]} at \texttt{base}$\,+\,8i$, computing the offset by shifting the index left by three. \coolname{} turns the call into \texttt{malloc(16}$n$\texttt{)}, and when it finds this indexing pattern used to address memory, it rescales the stride to 16 bytes, so \texttt{arr[i]} lies at \texttt{base}$\,+\,16i$ and the $n$ elements fill exactly the $16n$ bytes of the doubled allocation. Each element still holds only the 8-byte address of its structure, and the structure it points to keeps its x86 layout, so \texttt{arr[i]->p} is still found at offset~8 of that structure.

A heap capability covers the whole doubled block, so an overflow can reach the padding of its own object but not the neighboring object, and because the program never reads that padding back as a value, a pointer, or an index, whatever an overflow writes there has no effect on execution. The padding also helps the reconstruction helper, since an address computed just past the end of an object, such as an end-of-array pointer, still falls inside its own allocation rather than in a neighboring one.
In every case, including the elements of a rescaled pointer array, \coolname{} follows the original x86 semantics and stores only an 8-byte address in the slot. The capability itself is kept in a capability shadow, \coolname{}'s record of heap allocations, stack frames, and the static image, and is rebuilt from it on load (\ref{sec:phases:reconstruction}).

Because padding is appended to the end of each allocation rather than interleaved between fields, field offsets remain unchanged apart from rescaled pointer arrays. Consequently, calls we do not control (e.g., standard C library functions, system calls, or any other externally-linked libraries) see the original memory layouts, except that a rescaled pointer array passed to such a call would be seen at the wider stride. The exception is a pointer array crossing the pure-capability library boundary (e.g., \texttt{argv}), which the runtime marshals to match the boundary's expected capabilities rather than passing raw pointers.

The memory cost of this design is quantified in \ref{sec:eval:perf}.
This design does not give an attacker a capability-forging surface. Even where capability data does reside in memory, CHERI's hardware tag protection applies (\ref{sec:bg:cheri}) and the validity tag is kept by the hardware outside addressable memory, and any ordinary data write to a capability's in-memory representation clears its tag, so a modified or fabricated capability raises an exception on its next use. The expanded guest-visible memory holds only the 8-byte address rather than complete capability data, so an attacker's write cannot even attempt a forgery and can at most corrupt an address. On that address's next use, the helper re-derives a capability against the set of live roots, granting at most the bounds of the live object containing it and fail-stopping otherwise.
In Fig.~\ref{fig:ir_evolution} block (d) line 1, \coolname{} doubles the size requested in \texttt{malloc} from 64 to 128.
The product of the underlying lifter carries a copy of the original executable image and embeds the original globals, constants, and tables in the module so that data referenced by baked-in absolute addresses. Keeping each object at its original layout therefore lets pointers embedded in static objects (such as \texttt{.rodata} and other static data) stay at their original offsets and become capabilities on load via \coolname{}'s helper (\ref{sec:phases:shadow}), so no object boundaries have to be recovered inside static data and references between static objects stay correct by construction.

\paragraph{Identifying anchor points when def-use chain breaks.}
\label{sec:design:deciding_slots}
On natively compiled CHERI, once a capability, always a capability; CHERI does not perform pointer-integer casting and arithmetic like x86. Special derivation instructions (i.e., \texttt{CIncOffset} / \texttt{CSetOffset} on CHERI-RISC-V, and capability-register \texttt{ADD} / \texttt{SUB} on Morello) move where a capability points and narrow bounds, so the def-use chain for every capability is intact and the compiler knows exactly where each capability was derived from.
Working off x86 semantics, this def-use chain can break.
An example is that x86 frequently interleaves pointer and integers using the same slots; thus we cannot simply retype a slot into a capability once and for all, because the same slot may be reused for plain integer arithmetic in the very next moment. The underlying lifter's design also plays a role, as it spills pointer into a untyped emulated register (e.g., \texttt{@RAX} in Fig.~\ref{fig:ir_evolution} block (b) line 5 and 7).

To comprehend these x86 semantics, we designed a type-inference pass to decide a slot's ``capability-ness'' by checking every site that touches it. This works as an anchor point for \coolname{}'s reconstruction helper (later in ~\ref{sec:phases:reconstruction}) to route back to when the chain breaks.
In Fig.~\ref{fig:ir_evolution} block (d) line 7, 
\coolname{} marks \texttt{@RAX} as \texttt{cap\_slot} before the call to \texttt{touch()} when \texttt{\%p} spills into it.

\subsection{Phase 3: Capability Lowering}
\label{sec:phases:cherify}

Until this phase, pointers are still pointers. 
Before handing the recovered LLVM module to the CHERI backend we turn all identified pointers into capabilities, alongside deciding what provenance data these capabilities should carry.

\paragraph{Cherify: from pointers to capabilities.}
\label{sec:phases:reconstruction}
The def-use chain obtained from pointer recovery allows us to cherify pointers during compile time because we know where the pointer originates from. Where the chain is intact, such as a pointer being a \texttt{getelementptr} off a root \texttt{P}, and \coolname{} simply derives from \texttt{P}.
Where the chain breaks, we route the pointer through a reconstruction helper and hook it to the anchor point, and re-derives a capability from a set of roots we hold during execution.
Fig.~\ref{fig:ir_evolution} block (e) line 5, \texttt{\%p} follows the def-use chain  and was computed directly from \texttt{\%base}.
The call to \texttt{touch()} at line 7 breaks the chain, so we route it through the helper and reloaded as \texttt{\%p2} in line 8 and 9.

\paragraph{The reconstruction helper}
\label{sec:phases:shadow}

The reconstruction helper re-derives a capability by checking the pointer against a set of ``root'' capabilities. The more information we have, the finer we can justify what permission to give.
If no matching root is found, indicating that the pointer is either a wild pointer or forged one, the helper returns an untagged pointer which triggers CHERI's fail-stop mechanism on use intentionally.
(1) A heap object is bounded to its own allocation, that is, the doubled block returned by the allocator. The capability shadow's heap component records each allocation at every \texttt{malloc} and \texttt{free}, so a reconstructed heap pointer's authority is well-defined and traceable.
(2) For certain stack members with no def-use chain, nor \texttt{malloc}/\texttt{free}-like events to refer to, we use the stack itself as a reference rather than falling back to DDC like hybrid-capability.
Because every \texttt{call} pushes a return address on the stack, recording these addresses partitions the stack into regions, and a reconstructed stack capability is bounded to the region containing its address.
Each recorded return-address slot forms its own 8-byte region, excluded from the locals regions on either side, so a locals-bounded capability can never touch a return address or walk into another frame's locals. When the call returns and the stack gets popped, we retire the bound. Consequences and future work of this design are discussed in~\ref{sec:eval:gap}.
(3) The recovered LLVM module generated by the underlying lifter carries a copy of the original executable's globals, constants, and tables (i.e., jump tables, and global offset tables).
A pointer into these regions is bounded to this copy.
(4) Pointers originating from the execution environment (e.g., \texttt{argv}/\texttt{envp} strings),
and the standard streams (e.g., \texttt{stdin}/\texttt{stdout}), are re-derived from a set of roots we saved at process initialization.
(5) Code addresses, such as a return address or a function pointer, are first checked to see whether they point into the original program code. If so, we derive a capability from the \texttt{PCC} so that branching is still checked by hardware when taken; otherwise, we abort.

In Fig.~\ref{fig:ir_evolution} block (e), when the doubled \texttt{malloc(128)} executes, \coolname{}'s allocation shim would capture the memory range returned by the underlying CHERI allocator.
When \texttt{\%p2} is reconstructed, the helper finds that its address lies inside this allocation and returns a capability bounded to that 128-byte block, a bound that only becomes known at run time.
When writing back, the helper stores only the 8-byte address, as discussed in \ref{sec:design:cap_scale}.

\subsection{Phase 4: Optimization}
\label{sec:design:hotcold}

\coolname{}'s capability reconstruction is inevitably on the hot path. We selectively discuss two optimizations that reduce the number of reconstructions, and make each one cheaper. 

\paragraph{Dead Reconstructions Elimination}
\label{sec:phase:dre}

Pointers on x86 are casted back and forth as integers for address computations, yet phase~\ref{sec:phases:cherify} would route every such computation through the helper, including the many whose result is only used to compute another address and is then handed back as an integer. Since  no memory access is ever involved, we exclude sites when every transitive use of the reconstructed value is address arithmetic or a conversion back to an integer;
a reconstruction that reaches a load or a store, a comparison, a \texttt{phi} or a \texttt{select} is left untouched. Every dereference therefore still obtains its capability from a live reconstruction and is checked by the hardware exactly as before.

\paragraph{Repetitive Lookup Optimizations}
\label{sec:phase:caching}
Some of the remaining live reconstructions are repeating and highly predictable (e.g., a load inside a loop).
We obtain the site selection by first completing the next phase (see~\ref{sec:phases:codegen}),
building an instrumented variant of our recovered CHERI binary, and conduct a profile run on the same
small workload used for pointer recovery (see~\ref{sec:eval:setup}). This allows us to select and embed an inline cache that holds a \texttt{\{base, len, cap, epoch\}} record guarded by range and epoch checks.
On a cache hit, we could reuse a cached capability;
on a miss, the execution falls through the standard reconstruction path and refill the cache.
This allowed us to improve runtime performance without affecting correctness. 

\subsection{Phase 5: Compile \& Link}
\label{sec:phases:codegen}

Before compiling, we retype every pointer in the module to \texttt{ptr addrspace(200)}, restamp the data layout to \texttt{p200}, and select the pure-capability ABI for the target backend (\allowbreak\texttt{-mabi=l64pc128d} on CHERI-RISC-V with  \texttt{target-abi} module flag; \texttt{-mabi=purecap} \texttt{-march=morello} on Morello).
We also need to resolve cross-ISA divergences such as calling conventions and register file mappings. Although this is a shared problem across cross-architectural recompilation, compiling from x86 to CHERI pure-capability introduces some unique challenges.

For example, consider a call to the variadic function \\  \texttt{printf("\%s=\%d", name, val)}. On x86-64, all three arguments are passed via 64-bit general-purpose registers: the \texttt{format} pointer is passed via \texttt{rdi}; the string pointer \texttt{name} is passed via \texttt{rsi}; and the integer \texttt{val} is passed via \texttt{rdx};
when recompiling from x86-64 to standard RISC-V or AArch64, a recompiler can simply map these registers onto the target's corresponding register. 
When recompiling to pure-capability CHERI, however, this register-uniformity breaks. 
First, \texttt{format} and \texttt{name} both require capability reconstruction.
The \texttt{format}'s pointer-ness is known since it is a known standard library; \texttt{name}, however, is a variadic argument whose type cannot be uncovered by the callee's signature. \coolname{} therefore defers this decision to the recovered binary and let the helper inspect the \texttt{format} string at run time, and reconstruct \texttt{name} into a capability.
Second, the pure-capability ABI does not pass variadic arguments like standard RISC-V or AArch64. Instead they are packed into a contiguous \texttt{va\_list} stack region. \coolname{} must therefore pass the reconstructed \texttt{format} to the argument register per the target's calling convention (\texttt{ca0} on CHERI-RISC-V  and \texttt{c0} on Arm Morello), and spill the reconstructed \texttt{name} and plain integer \texttt{val} into this stack region in the callee's expected layout to match the calling convention.

\section{Evaluation}
\label{sec:eval}
\label{sec:evalframework}
\coolname{}'s position is difficult to evaluate as there is no single fair baseline.
While the original x86-64 binary is a good reference for verifying functionality, it targets a different ISA and operates without capability protection;
since no existing binary translation framework can target pure-capability CHERI, the closest alternative solutions are cross-ISA frameworks that recompile x86 binaries to standard RISC-V and Arm Morello, yet this approach can only run under CHERI's hybrid-capability mode.
Native pure-capability CHERI binaries compiled from source
serves as an example of how a modern, capability-aware compiler would structure memory layouts, bounds, and provenance when rich source information is available.

Our evaluation is centered around the feasibility of how an untyped, legacy x86 binary be retrofitted into the CHERI capability model without source assistance, and characterize the friction.
We first examine \emph{\func{}}, whether or not \coolname{} can retain the function of the original binary under CHERI pure-capability without breaking the application logic. 
Then we discuss 
\emph{\cost{}} to understand why capability retrofitting incurs overhead and where it concentrates.
Lastly we examine 
\emph{\prot{}} and discuss how the information we recovered supports \coolname{} on recovering capability semantics and utilizing CHERI's capability model.

\subsection{Environment Setup}
\label{sec:eval:setup}
\label{sec:eval:benchsel}

\begin{table}[t]
\centering\footnotesize
\caption{Evaluated SPECint 2006 workloads and their key memory characteristics.}
\label{tab:benchprofile}
\resizebox{\columnwidth}{!}{%
\begin{tabular}{@{}lll@{}}
\toprule
\textbf{Benchmark} & 
\textbf{Primary Data Structures} & \textbf{Dominant Pointer Pattern} \\
\midrule
\texttt{mcf}         & Linked graphs & Deep node traversals, pointer chasing \\
\texttt{astar}              & C++ node grids & Non-contiguous heap allocations \\
\texttt{libquantum}    & Flat arrays & Uniform linear striding, minimal allocation \\
\texttt{hmmer}             & Dynamic matrices & Base-relative interior pointer arithmetic \\
\texttt{sjeng}          & Scalar boards & Integer arithmetic, recursion (control-dominated) \\
\texttt{bzip2}               & Sliding buffers & Sequential arithmetic, indirect sort indexing \\
\texttt{gobmk}         & Global tables & Multi-level pointer arrays, deep call stacks \\
\texttt{h264ref}          & Function tables, byte arrays & Dense function pointers, packed buffer indexing \\
\texttt{gcc}         & Arenas, trees, hash tables & Obstack/arena arithmetic, \texttt{setjmp}/\texttt{longjmp} \\
\texttt{omnetpp}         & C++ object graphs & Virtual dispatch, exception unwinding \\
\texttt{perlbench}         & Interpreter values (SVs) & Pointer/integer punning, \texttt{longjmp} \\
\texttt{xalancbmk}         & C++ DOM trees & Deep virtual hierarchies, exceptions \\
\bottomrule
\end{tabular}}
\end{table}

Evaluation for CHERI is constrained by platform availability. Physical CHERI-RISC-V exists only as FPGA soft cores rather than mass-market ASICs, and Arm Morello boards remain a limited-run research prototype. We were fortunate enough to get access to  a physical CHERI Arm Morello board running CheriBSD, yet since \coolname{} supports two CHERI architectures, we also run a CheriBSD for each ISA inside QEMU with CHERI TCG extensions~\cite{QEMU,cheribsd}.
We emphasize that QEMU serves strictly as our execution and measurement harness and it is not a runtime dependency. Every recovered binary \coolname{} produces is a standalone pure-capability ELF natively runnable on any compliant hardware or emulator.
While QEMU-emulated CheriBSDs do not model hardware-level cache or bus contention, they provide a complete and accurate CHERI capability model emulation.
We also conducted a fine-grained examination of how the retrofitted binary behaves, and quantified the architectural accommodations required to bridge the semantic gap between untyped x86 and CHERI for both ISAs.
While \coolname{} fully supports both architecture and has been verified under CHERI-RISC-V emulation, we focus on Morello due to hardware availability in this evaluation, and intend to run the evaluation on physical CHERI-RISC-V the moment hardware access becomes available (\ref{sec:discussion:hardware}).

We evaluate \coolname{} using the SPECint 2006 suite for three reasons.
First, the suite covers a diverse range of pointer usage patterns, as described in Table~\ref{tab:benchprofile}. This allows us to stress-test \coolname{}'s pointer-to-capability recovery on representative real-world workloads.
Second, SPECint 2006 contains programs that the CHERI toolchain does not support out of the box without manual source porting.
Although \texttt{400.perlbench} and \texttt{403.gcc} compile with the CHERI compiler, both would fault at runtime on the SPEC workloads due to their 2006-era code patterns and pointer-manipulation idioms such as moving pointers through integers.
This split allows us to obtain both working native CHERI binaries as a reference baseline, and COTS binaries modern CHERI compiler does not support unless extra porting was done.
Third, SPECint 2006 is widely used as the standard baseline for binary translators, including the underlying lifter, MirrorBall~\cite{mirrorball}, which makes our results comparable with prior work on
legacy-binary recompilation.
We restrict the evaluation to the integer benchmarks because the pointer-versus-integer ambiguity that \coolname{} resolves arises in general-purpose registers; floating-point and vector
registers do not carry pointer provenance.

SPECint 2006 provides three workloads.
For pointer recovery and optimization (\ref{sec:phases:ptrrecover}, \ref{sec:phase:caching}), we traced each x86 binary using the smallest SPEC \texttt{test} workload.
For evaluation on QEMU, we use the larger \texttt{train} workload for both ISAs due to QEMU-CHERI's simulation cost being prohibitively time-consuming. On the physical hardware, we use both \texttt{train} and the largest \texttt{ref}.
This workload separation was done intentionally to ensure that \coolname{} executes reliably on larger, unseen workloads containing untraced pointers and across unexercised code paths.

\subsection{\func{}}
\label{sec:eval:functional}

\coolname{}'s first milestone is to retain the functionality of the original binary but under CHERI pure-capability.
We build all twelve x86-64 benchmark binaries at \texttt{-O2}, across two GCC major versions, \texttt{gcc-11} and \texttt{gcc-13}, and from that point on treat each stripped binary as our sole artifact. No source, debug symbols, or compiler-specific metadata is disclosed to either stage of the pipeline.
Evaluating across two distinct compiler versions confirms that \coolname{}'s capability recovery generalizes across instruction-selection and register-allocation strategies rather than being implicitly tuned to one compiler's choices.
At last, each benchmark is recompiled to two CHERI ISAs using each target's stock, unmodified upstream CHERI Clang/LLVM-17 backend, with the same \texttt{-O2} optimization. Apart from that, we build the native pure-capability reference using the same CHERI Clang/LLVM-17 compiler at \texttt{-O2}.

Since \coolname{}'s dynamic tracing (\ref{sec:phases:ptrrecover}) only selects which sites are eligible for the compile-time fast path (\ref{sec:phases:ptrrecover}) and the inline cache (\ref{sec:phase:caching}), an untraced or
previously-unexercised pointer site would go through the same reconstruction helper (\ref{sec:phases:shadow}) that every other unresolved site goes through.
Under pure-capability execution, every memory access must present a valid, tagged, and appropriately bounded capability, or the fail-stop CheriBSD will immediately raise a capability exception and terminate execution. 
Thus any false negative such as mis-classifying a pointer as a scalar, omitting its tag, or overly restrictive bounds, will trigger an unrecoverable trap.
Consequently, an end-to-end execution that passes the SPECint 2006 \texttt{specdiff} guarantees that every capability dereferenced along the exercised path holds a valid tag and bounds wide enough for the access.
Across every configuration we evaluated, \coolname{} completed execution without a single capability fault and passed \texttt{specdiff}.
This cross-input result further confirms that \coolname{} can recover valid capabilities across diverse workloads and execution paths, and that retrofitting CHERI pure-capability to legacy x86 semantics across diverse pointer patterns is feasible.
Moreover, an over-tight bound would fail-stop under pure-capability, hence completing all workloads without a fault means the reconstruction helper did not falsely reject a single legitimate access along any exercised path. The precision concern of bounding permission too tight or loose discussed in \ref{sec:problem:capmeta} therefore narrows down to overly loose bounds, later discussed in~\ref{sec:eval:gap}.

During our experiment, both \texttt{403.gcc} and \texttt{400.}\allowbreak\texttt{perlbench} would compile with the same stock CHERI Clang/LLVM-17 at pure-capability \texttt{-O2}, yet each triggers 54 and 18 warnings of \texttt{-Wcheri-}\allowbreak\texttt{capability-misuse}. 
For example, in \texttt{403.gcc}, a splay tree stores pointers in a plain integer value field, which keeps only the address and discards the capability provenance data. At \texttt{alias.c:206}, these integer address were casted back to a pointer, resulting an untagged capability that faults on its first dereference.

\coolname{}'s approach would route the loaded integer through the reconstruction helper, which compares the address against the set of live roots (heap allocations recorded at malloc/free, stack regions, and static image segments, etc). If the address falls inside a live root, the helper returns a capability bounded to that root; otherwise it returns an untagged capability that fail-stops on use. This ensures every dereference is bounded to the live root containing its address, which is much tighter than the ambient DDC of the hybrid capability and the original x86.
We want to re-state that such errors only happen in legacy GCC and Perl, and \coolname{}'s approach is inevitably looser than a well-ported, newly written binary compiled using native CHERI compiler. But until the day such a port is finished, \coolname{} is a justifiable drop-in for binaries that the native pure-capability does not support at all.

\subsection{\cost{}}
\label{sec:eval:perf}

Reconciling x86 semantics with CHERI's capability model requires every recovered pointer to eventually be turned into a tagged, bounded capability. We compare three binary configurations executed on the CHERI Morello hardware:
(1) the plain, standard AArch64 binary recovered by the underlying Mirrorball, which is not capability-aware and contains no pointer and spatial protection; (2) the pure-capability binary recovered by \coolname{}, with spatial memory safety enforced by CHERI capabilities on every access, whether its provenance is carried or reconstructed; (3) the native CHERI reference compiled directly from source.
Measured on the physical CHERI Morello board across all twelve benchmarks under the full SPEC \texttt{ref} workload, \coolname{} achieves pure-capability protection at a geomean cost of $2.32\times$ (\texttt{gcc-13}) and $2.46\times$ (\texttt{gcc-11}), a $2.39\times$ combined geomean, over the plain, non-capability cross-recompilation baseline (Table~\ref{tab:refhw}).\footnote{For \texttt{h264ref}, the \texttt{ref} run is the \texttt{foreman} baseline input for \coolname{}, the baseline, and the native reference alike, because the native pure-capability build faults on the main-profile input.}
Against native CHERI, the ten benchmarks that have a from-source pure-capability reference show the underlying Mirrorball alone incurs a $4.70\times$ (\texttt{gcc-13}) and $4.72\times$ (\texttt{gcc-11}) geomean slowdown with only hybrid capability protection.
While together this yields an overall $9.92\times$ and $10.32\times$ overhead comparing \coolname{} to native CHERI, the compiled-from source speed is fundamentally unattainable for unsupported legacy codebase or COTS software whose build pipelines are lost, such as \texttt{gcc} and \texttt{perlbench}.
Although we do not have CHERI-RISC-V hardware, for the benchmarks evaluated on both ISAs the executed-instruction-count geomean collected on QEMU is 14\% lower on CHERI-RISC-V than on Morello.

Although \coolname{} doubles allocation sizes, \texttt{mcf}, \texttt{bzip2}, and \texttt{sjeng} stay at or near $1\times$ resident set size (RSS) because the extra virtual pages remain untouched. 
RSS grows noticeably only when \coolname{} causes the workload to take up substantially more physical memory. 
As a result, workloads with many small heap allocations and pointers, such as \texttt{astar}, \texttt{omnetpp}, and \texttt{perlbench}
reach about $5\times$ RSS; \texttt{gcc}, \texttt{h264ref}, \texttt{xalancbmk}, and \texttt{gobmk} rely on fewer, larger structures and land between $2$ and $3\times$.

\begin{table}[t]
\centering\footnotesize
\caption{Wall-clock and peak-RSS ratio comparing \coolname{} and the underlying lifter's non-CHERI aware recompilation. Measured on the CHERI Arm Morello board with the full SPEC \texttt{ref} workload. Overall geomean: $2.39\times$ wall clock and $2.45\times$ peak RSS for gcc-11/gcc-13.}
\label{tab:refhw}
\resizebox{\columnwidth}{!}{%
\begin{tabular}{lcccc}
\toprule
 & \multicolumn{2}{c}{\textbf{Wall clock}} & \multicolumn{2}{c}{\textbf{Peak RSS}} \\
\cmidrule(lr){2-3} \cmidrule(lr){4-5}
\textbf{Benchmark} & \textbf{gcc11-O2} & \textbf{gcc13-O2} & \textbf{gcc11-O2} & \textbf{gcc13-O2} \\
\midrule
mcf              & $0.82\times$ & $0.76\times$ & $1.01\times$ & $1.02\times$ \\
libquantum       & $1.62\times$ & $1.78\times$ & $4.84\times$ & $4.85\times$ \\
hmmer            & $1.12\times$ & $1.01\times$ & $1.60\times$ & $1.60\times$ \\
bzip2            & $2.06\times$ & $1.89\times$ & $1.05\times$ & $1.06\times$ \\
sjeng            & $3.07\times$ & $3.19\times$ & $1.19\times$ & $1.14\times$ \\
astar            & $2.21\times$ & $2.04\times$ & $5.03\times$ & $5.00\times$ \\
gobmk            & $1.48\times$ & $1.51\times$ & $2.98\times$ & $2.81\times$ \\
gcc              & $3.32\times$ & $3.43\times$ & $2.07\times$ & $2.22\times$ \\
h264ref          & $3.76\times$ & $3.25\times$ & $2.39\times$ & $2.33\times$ \\
perlbench        & $5.86\times$ & $4.01\times$ & $5.35\times$ & $5.50\times$ \\
omnetpp          & $4.15\times$ & $4.21\times$ & $4.94\times$ & $4.94\times$ \\
xalancbmk        & $5.19\times$ & $5.05\times$ & $2.44\times$ & $2.45\times$ \\
\midrule
\textbf{GEOMEAN} & $2.46\times$ & $2.32\times$  & $2.45\times$ & $2.44\times$ \\
\bottomrule
\end{tabular}}
\end{table}

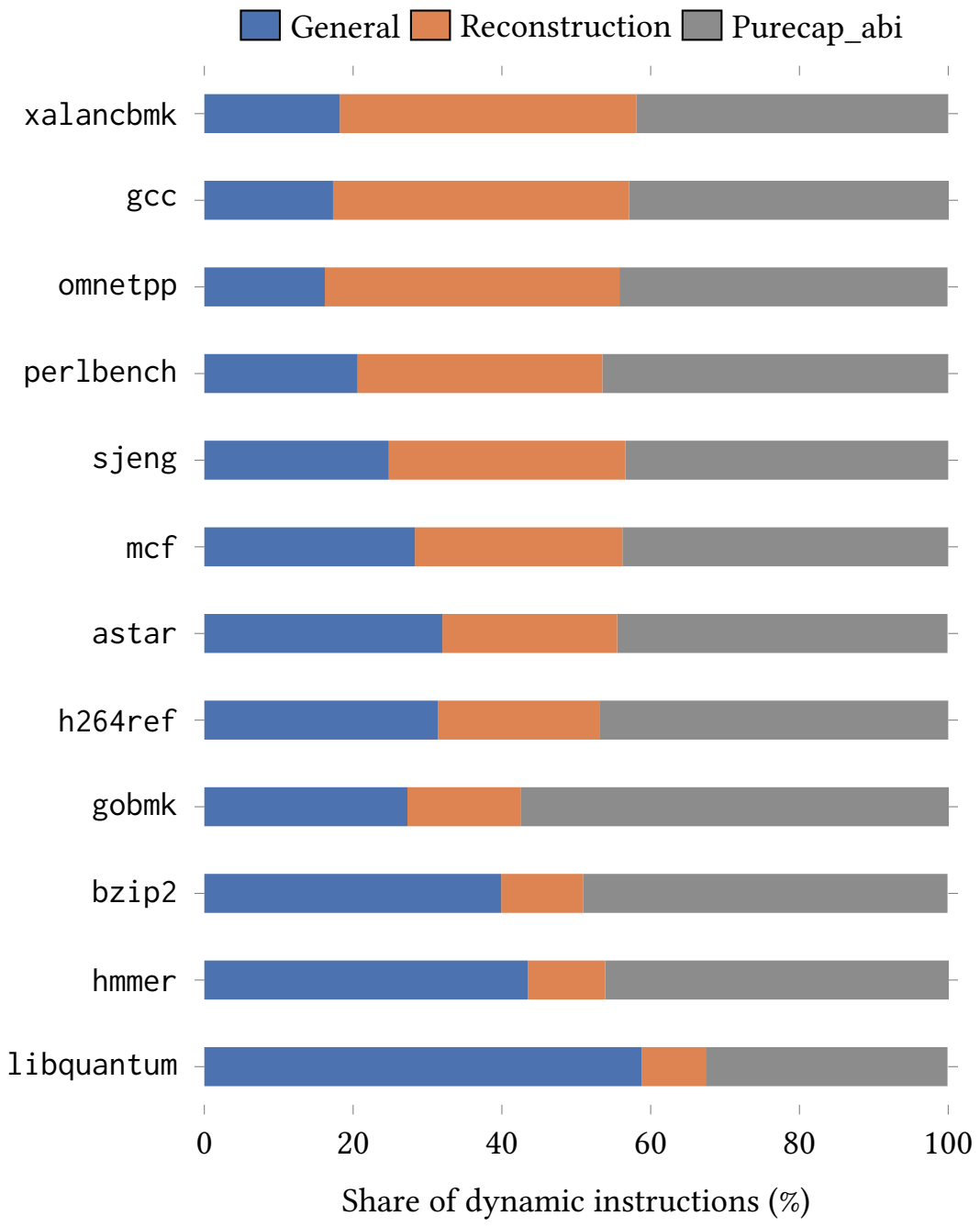
\begin{figure}[t]
\centering
\begin{tikzpicture}
\begin{axis}[
    xbar stacked,
    width=0.82\columnwidth,
    height=9cm,
    bar width=8pt,
    xmin=0, xmax=100,
    xlabel={Share of dynamic instructions (\%)},
    xlabel style={font=\scriptsize},
    x tick label style={font=\scriptsize},
    y tick label style={font=\scriptsize\ttfamily},
    symbolic y coords={libquantum,hmmer,bzip2,gobmk,h264ref,astar,mcf,sjeng,perlbench,omnetpp,gcc,xalancbmk},
    ytick=data,
    enlarge y limits=0.04,
    legend style={at={(0.5,1.01)},anchor=south,legend columns=3,font=\scriptsize,draw=none},
    legend cell align={left},
    axis line style={draw=none},
    y axis line style={draw=none},
    tick align=outside,
    major tick length=2pt,
]
\addplot[fill=barlifter, draw=none] coordinates {(58.8,libquantum) (43.5,hmmer) (39.9,bzip2) (27.3,gobmk) (31.4,h264ref) (32.0,astar) (28.3,mcf) (24.8,sjeng) (20.6,perlbench) (16.2,omnetpp) (17.3,gcc) (18.2,xalancbmk)};
\addplot[fill=barrecon, draw=none] coordinates {(8.6,libquantum) (10.4,hmmer) (11.0,bzip2) (15.2,gobmk) (21.7,h264ref) (23.5,astar) (27.9,mcf) (31.8,sjeng) (32.9,perlbench) (39.6,omnetpp) (39.8,gcc) (39.9,xalancbmk)};
\addplot[fill=barabi, draw=none] coordinates {(32.5,libquantum) (46.2,hmmer) (49.0,bzip2) (57.6,gobmk) (46.9,h264ref) (44.4,astar) (43.8,mcf) (43.4,sjeng) (46.5,perlbench) (44.1,omnetpp) (43.0,gcc) (41.9,xalancbmk)};
\legend{General,Reconstruction,Purecap\_abi}
\end{axis}
\end{tikzpicture}
\caption{Instruction attribution of SPECint 2006 benchmarks on CHERI-Morello (\texttt{gcc13-O2}) running the \texttt{train} input on QEMU. Each bar is the benchmark's dynamic instructions collected at runtime, grouped and normalized to 100\%. Reconstruction includes every non-capability instruction inside \coolname{}'s helper for bookkeeping, calculating, and deciding what a reconstructed capability should contain; Purecap\_abi includes the general capability traffic, and the traffic that actually transforms a pointer into a capability once that decision is made by the helper.
}
\label{fig:attribution-bar}
\end{figure}

\paragraph{Workload Characterization}
\label{sec:eval:buckets}
Decomposing the executed instruction streams and overhead we observed a key insight that the bottleneck in retrofitting hardware capabilities does not stem from CHERI enforcement, but from a common design of modern binary lifters.
To better understand where the workload concentrates, we classified it into three categories:
(1) Reconstruction: the share of non-capability instructions executed inside \coolname{}'s capability reconstruction helpers. This includes the cost of deciding what provenance data to restore, and tasks such as calculating the bounds.
(2) Purecap\_ABI: the share of capability-manipulating instruction.
This includes general capability traffic that the native pure-capability also has, and the traffic that the reconstruction helpers issue to rebuild a tagged capability.
(3) General: standard opcodes executing outside any reconstruction helper.

Continuing with the \texttt{printf} example from~\ref{sec:phases:codegen}, handling \texttt{rdi}, \texttt{rsi}, and \texttt{rdx} before the call belongs to the General share. Once
inside the reconstruction helper, \coolname{} scans \texttt{"\%s=\%d"}, decides that the first variadic argument \texttt{name} requires special handling, and determines its provenance, along with computing where in the \texttt{va\_list} buffer each argument sits, belongs to the Reconstruction share. Finally, building \texttt{format} and \texttt{name}
capabilities, storing them into the packed buffer, and dispatching to the
CHERI \texttt{libc} call, are capability instructions counted as the Purecap\_ABI share.
Take CHERI-Morello compiled at \texttt{gcc13-O2} for example,
Fig.~\ref{fig:attribution-bar} shows this decomposition across benchmarks, sorted by the Reconstruction share. Pointer-intensive C/C++ workloads (\texttt{gcc}, \texttt{xalancbmk}, \texttt{omnetpp}, \texttt{perlbench}) generally have a higher reconstruction share.
The mixed integer workloads (\texttt{gobmk}, \texttt{h264ref}, \texttt{astar}, \texttt{mcf}, \texttt{sjeng}) sit in between. \texttt{mcf} is a pointer-chasing graph walk, while \texttt{sjeng}'s recursive search pushes a frame record on every call, and the capability-management instructions of those pushes are counted as Reconstruction.
The compute-bound workloads (\texttt{hmmer}, \texttt{libquantum}, \texttt{bzip2}) stay near or under 11\% Reconstruction because the regular access keeps provenance information recoverable statically. The base-relative array walks are rewritten into plain integer operations by \coolname{}'s dead-reconstruction pass, and the inline cache absorbs the repeating routing, leaving few live reconstructions on the hot path.
We further dissect the reason behind both of these capability costs, and found that a significant portion is directly driven by how lifters model x86 registers.

\paragraph{Register-as-memory inflates both buckets}
\label{sec:eval:mechanism}
\label{sec:eval:lifter}
\label{sec:eval:benchcost}
The underlying lifter models each x86 architectural register as a global LLVM variable (e.g., in Fig.~\ref{fig:ir_evolution}(b), the x86 register \texttt{rax} becomes \texttt{@RAX}). This register-as-memory representation is broadly adopted in other binary lifters because it vastly simplifies the translation across arbitrary x86 control flow ~\cite{binrec,mirrorball,QEMU,revng17}. However, while being convenient for conventional recompilation, this design is specifically costly when retrofitting binaries to pure-capability CHERI.
While LLVM's standard \texttt{mem2reg} pass can typically promote such memory references, it fails to optimize our underlying lifter due to it using a single-block-per-function layout
rather than a traditional per-function CFG. 

Because emulated registers reside in untyped global memory, values are continuously spilled and reloaded across basic blocks and function boundaries, causing the def-use chain to break.
Under CHERI, this inflates the execution in two places.
First, whenever the def-use chain breaks, \coolname{} must invoke the reconstruction helper to re-verify whether or not the reloaded value is a capability, and redetermine the provenance data required to construct the capability, which inflates the Reconstruction bucket;
second, each reconstructed value must then be rebuilt into a tagged capability---the helper issues capability loads, stores, and bounds-setting instructions to materialize it, and the lifted body issues further capability loads and stores to spill and reload capability-typed registers across the broken def-use chain---which together bloat the Purecap\_abi share.
On Morello (Fig.~\ref{fig:attribution-bar}), both inflations grow with a workload's pointer intensity and together account for roughly 80\% of the executed instructions in the pointer-heavy C/C++ benchmarks.
Despite \coolname{}'s optimization effort, a structural redesign of the underlying LLVM module that is friendlier to this cross-ISA, pointer-to-capability transformation remains desirable.

\subsection{\prot{}}
\label{sec:eval:protection}

A direct follow up question would be to examine if the binaries produced by \coolname{} can actually trigger CHERI's capability model; and what information we need to tighten permissions to reduce over-privileged false positives.

\paragraph{Verifying bounds in SPEC binaries}
\label{sec:eval:protection-spec}
We instrumented the recovered CHERI binaries and inspected \coolname{}'s heap and stack bounding.
We traced all 200,886 heap allocations made through \texttt{malloc}, \texttt{calloc}, and \texttt{realloc}, and every one of them was doubled and bounded to its doubled block, as designed in~\ref{sec:design:cap_scale}.
In \texttt{mcf}, for example, each of the 11,972 allocations of the 104-byte \texttt{struct node} receives a 208-byte block and a capability bounded to it.
To check the stack bounds, we ran the benchmarks in an audit mode that compares every reconstructed capability against the frame region it should receive. Out of 390,831,993 reconstructions, 388,061,870 were stack pointers, and every one of them received exactly the intended region bound. The remainder were non-stack operations that traversed the same instrumentation path (e.g., heap shadow or static image intervals).
Thus every capability we reconstruct behaves exactly as designed, heap and stack bounds land precisely where \coolname{} says they should. A residual tightness gap  is later discussed at the end of this subsection.

\begin{figure*}[t]
\centering
    \includegraphics[width=0.9\linewidth]{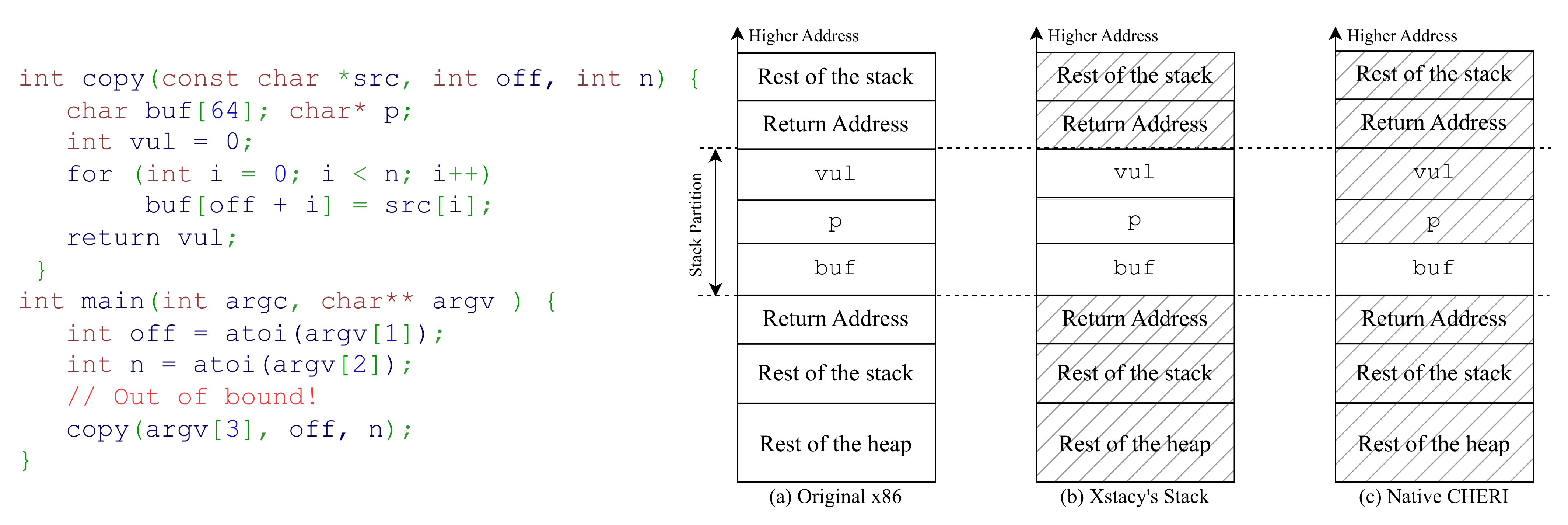}
\caption{Granularity gap between \coolname{} and native CHERI, demonstrated using an overflow in \texttt{copy}. The shaded out area represents the region protected by the capability model.
On (a) x86, 
a corrupted \texttt{*buf} can reach not only the entire stack, but also walk into the heap, the static/global image, or even the text/code.
On (b) \coolname{}, \texttt{*buf} is bounded at most to the stack partition frame region, so an overflow from a local object can not reach the return address or other frames. Inside the frame region, an overflow could still overwrite neighboring non-capability locals such as \texttt{vul} and the capability \texttt{*p}, but doing so would result in \texttt{*p} later faults upon dereferenced.
On (c) native CHERI, the capability \texttt{*buf} is strictly bounded to the 64-byte object; even adjacent locals in the same frame are unreachable.
}

\label{fig:frame-containment}
\end{figure*}

\paragraph{Bounding objects from recovered information}
\label{sec:eval:protection-x86}
\label{sec:eval:gap}

\begin{table}[t]
\centering\footnotesize
\caption{Case studies testing whether CHERI pure-capability mechanisms triggers.
$\checkmark$: the capability check traps at the offending access;
$-$ means the overflow could happen but limited to certain scenarios;
$\times$: no capability check fires. Other faults can still occur (e.g., on x86, a wild access to an \emph{unmapped} page raises a page fault, whereas one into mapped memory goes undetected).
\emph{Hybrid} is a cross-ISA recompiler running under CHERI's hybrid-capability ABI (\ref{sec:background:relatedwork});
\emph{Pure} is the native binary compiled from source for the pure-capability ABI.}
\label{tab:protection}
\resizebox{\columnwidth}{!}{%
\begin{tabular}{@{}lcccc@{}}
\toprule
\textbf{Cases} & \textbf{x86} & \textbf{Hybrid} & \textbf{\coolname{}} & \textbf{Pure} \\
\midrule
 Heap overflow to adjacent object   & $\times$& $\times$ & \checkmark          & \checkmark \\
 Use-after-free                         & $\times$& $\times$ & \checkmark          & \checkmark \\
 Wild pointer to unmapped target & $\times$& $\times$ & \checkmark          & \checkmark \\
 Fabricated / injected code pointer & $\times$& $\times$ & \checkmark          & \checkmark \\
 Stack overflow leaving the stack        & $\times$& $\times$ &\checkmark          & \checkmark \\
 Stack overflow within the stack         & $\times$& $\times$ & $-$                 & \checkmark \\
\bottomrule
\end{tabular}}
\end{table}

Unlike dynamic heap allocations, stack locals present a distinct challenge when def-use chains break.
We built a separate set of unit tests to see if \coolname{} can actually trigger CHERI's pure-capability mechanism, as listed in Table~\ref{tab:protection}.
Our threat model assumes an attacker who already has an arbitrary out-of-bounds memory read or write primitive, obtained through some existing memory-safety bug in the original x86 program.
Our question is whether each of the listed cases could be contained by the hardware capability check,
independent of how the surrounding exploit is organized. 
Hybrid-capability's legacy pointers are authorized only by the ambient DDC/PCC rather than a per-object bound (\ref{sec:background:relatedwork}), every case in the Hybrid column includes the ambient authority.

The Hybrid column was evaluated on the physical Morello board and the CHERI Arm Morello QEMU emulation; the \coolname{} and Pure columns were evaluated on both the physical Morello board, and both the CHERI Arm Morello and the CHERI-RISC-V QEMU emulation.
The results are consistent across platforms for these six case studies.
\coolname{} blocks five of the six cases, while hybrid-capability blocks none. 
Use-after-free can be caught because \texttt{free} removes the allocation from \coolname{}'s live-root set, so any later reconstruction of that address fail-stops. If the freed address has already been reused by a new allocation, however, a re-derived pointer receives the new object's bounds rather than faulting.
As discussed in \ref{sec:phases:shadow}, when a stack pointer retains no def-use information at all, our reconstruction helper bounds it to the stack region containing its address, as described in Fig.~\ref{fig:frame-containment}.
In such specific cases, an overflow from one local object into another within the same frame region goes undetected, although it can never reach the return address or another frame. This reflects the current granularity of \coolname{}'s stack bounds.
For cases that require cross-frame interaction, such as caller-allocated arguments, we distinguish constant compile-time offsets from runtime-computed indices.
Constants are compiler-generated layouts that already exist during lifting, so we can authorize and narrow access to the exact access region at compile time; runtime indices carry no known extents, so at runtime we instead look up which return-address-marked region the pointer's address falls in, and deny any access that wanders outside it.
In addition, we tested whether the extra space in \coolname{}'s widening design (\ref{sec:design:cap_scale}) is reachable by overflowing an allocation. Because each object's capability is bounded to its doubled block, an overflow can write into the padding but will never reaches any adjacent object, and any recovered binary will not read the padding back as a value, a pointer, or an index. The overflow of Fig.~\ref{fig:capexample} could therefore happen inside the 16-byte padding, but the extra data in the padding would not be consumed, and the neighboring \texttt{adj} stays out of reach.

We want to be clear that these case studies are only designed to understand whether the CHERI mechanism recovered by \coolname{} fires at all under a known primitive, rather than to claim protection against a scaled and diverse attack. We leave verifying with an established suite such as Juliet~\cite{juliet} and RIPE~\cite{ripe} as future work (\ref{sec:discussion:coverage}).
\coolname{} and its reconstruction helper are thus a strong lever into the pure-capability world. Although it is not yet as close as native CHERI, the more information we can recover, the finer the capability it can retrofit. Exploring what information we could add to \coolname{}'s pipeline is interesting future work (\ref{sec:phases:backstop}).

\section{Discussions and Future Works}
\label{sec:discussion}

\subsection{Evaluation On Physical CHERI-RISC-V }
\label{sec:discussion:hardware}
As noted in \ref{sec:eval:setup}, our CHERI-RISC-V results remain QEMU-only. 
We emphasize that software emulation impacts only performance overhead measurements. CHERI-QEMU's TCG capability checks implement the same tag/bounds/permission semantics as the
hardware~\cite{QEMU,cheribsd}. We have not independently cross-validated fault-for-fault parity between the emulated and the physical Morello on a shared configuration, and we treat this as an assumption inherited from CHERI-QEMU's own validation rather than a result of this paper.
Since \coolname{}'s executed instruction count on CHERI-RISC-V is 14\% lower than on Morello for the benchmarks evaluated on both ISAs, measuring \coolname{}'s performance on physical CHERI-RISC-V hardware is an anticipated future work.

\subsection{Closing The Granularity Gap}
\label{sec:phases:backstop}

As discussed in \ref{sec:eval:gap}, there is a residual precision gap in \coolname{}'s current implementation. This gap is not a limitation of our design, and by integrating more sophisticated analysis and recovering information, this gap can be reduced.
Conceptually, \coolname{}'s lookup-and-derivation process mirrors how native CHERI compiler operates. Both native and \coolname{} enforce that every valid pointer descends from an authorized root capability. The difference lies in the information availability; the native compiler has rich source-level information and object declarations to assign bounds while compiling, and \coolname{} relies on program analysis and justifiable runtime anchors. 
As discussed in Sec~\ref{sec:eval:gap}, the richer the information our analysis can recover, the tighter our capability bounds can approximate native precision.
To close this gap, we outlined two future work directions:
(1) Constructing a more comprehensive def-use chain. Integrating analysis such as Value-Set Analysis (VSA\cite{balakrishnan-reps}) and TIE\cite{tie}-style type inference independent of the pointer recovery trace could resolve a more comprehensive def-use chain rather than falling back to the coarser reconstruction helper.
(2) Preserving def-use chain via register promotion. A substantial driver of requiring capability reconstruction and the broken of def-use chains is the binary lifter's register-as-memory design. Implementing a dedicated register promotion pass would largely eliminate unnecessary traffic and reduce the overhead.

\subsection{Legacy binaries and other benchmarks}
\label{sec:discussion:coverage}

\coolname{} unlocks the door to retrofitting unmaintainable x86 binaries that can no longer be rebuilt or patched from source to CHERI pure-capability.
Moving forward, we aim to push the boundaries even further:
(1) Supporting legacy and obsolete ABIs. Binaries built with older compilers (e.g., GCC 3.x/4.x) can make pointer recovery and slot classification harder to generalize. Evaluating \coolname{} across older binaries and ABIs would tell us how much of our current precision depends on patterns specific to modern compilers.
(2) Exploring standardized exploit benchmarks. Although we were able to trigger capability exceptions via case studies, extending this analysis to comprehensive vulnerability benchmarks such as NIST Juliet~\cite{juliet} and RIPE~\cite{ripe} could let us systematically measure our protection and quantify edge-cases.

\section{Conclusion}
\label{sec:conclusion}
Building memory safety into critical programs has mostly been a source-to-binary story, leaving a substantial population of legacy software systems out in the cold. This is especially problematic when such software has known vulnerabilities but there is no alternative to keep using the defective software because a replacement is not yet ready.

\coolname{} demonstrates that retrofitting such existing binaries with genuine, hardware-enforced pure-capability protection using a path of binary translation is practically feasible.
Our paper makes explicit what protection can be delivered in this manner; the remaining gap versus CHERI binaries compiled from source code with programmer-inserted native constructs is mostly a matter of refining granularity rather than missing capability machinery.
To our knowledge, our work is the first to retrofit pure-capability protection to existing programs
from binary executables alone. It presents a pathway to mitigating security vulnerabilities in legacy programs while they are being rewritten from scratch.
Our benchmarks were performed using a prototype Arm Morello board. As the AArch64 platform is making significant strides in performance gains from generation to generation and RISC-V is likely to keep pace, it is entirely conceivable that cross-compiled security-retrofitted binaries will eventually run faster on future hardware than the original input binaries ever ran on x86.

\bibliographystyle{ACM-Reference-Format}
\bibliography{sample-base}


\begin{thebibliography}{50}


\ifx \showCODEN    \undefined \def \showCODEN     #1{\unskip}     \fi
\ifx \showISBNx    \undefined \def \showISBNx     #1{\unskip}     \fi
\ifx \showISBNxiii \undefined \def \showISBNxiii  #1{\unskip}     \fi
\ifx \showISSN     \undefined \def \showISSN      #1{\unskip}     \fi
\ifx \showLCCN     \undefined \def \showLCCN      #1{\unskip}     \fi
\ifx \shownote     \undefined \def \shownote      #1{#1}          \fi
\ifx \showarticletitle \undefined \def \showarticletitle #1{#1}   \fi
\ifx \showURL      \undefined \def \showURL       {\relax}        \fi
\providecommand\bibfield[2]{#2}
\providecommand\bibinfo[2]{#2}
\providecommand\natexlab[1]{#1}
\providecommand\showeprint[2][]{arXiv:#2}

\bibitem[Abadi et~al\mbox{.}(2005)]%
        {cfi}
\bibfield{author}{\bibinfo{person}{Mart\'{\i}n Abadi}, \bibinfo{person}{Mihai
  Budiu}, \bibinfo{person}{\'{U}lfar Erlingsson}, {and} \bibinfo{person}{Jay
  Ligatti}.} \bibinfo{year}{2005}\natexlab{}.
\newblock \showarticletitle{Control-Flow Integrity}. In
  \bibinfo{booktitle}{\emph{Proceedings of the 12th ACM Conference on Computer
  and Communications Security}} \emph{(\bibinfo{series}{CCS ‘05})}.
  \bibinfo{publisher}{Association for Computing Machinery},
  \bibinfo{pages}{340--353}.
\newblock
\href{https://doi.org/10.1145/1102120.1102165}{doi:\nolinkurl{10.1145/1102120.1102165}}


\bibitem[Altinay et~al\mbox{.}(2020)]%
        {binrec}
\bibfield{author}{\bibinfo{person}{Anil Altinay}, \bibinfo{person}{Joseph
  Nash}, \bibinfo{person}{Taddeus Kroes}, \bibinfo{person}{Prabhu Rajasekaran},
  \bibinfo{person}{Dixin Zhou}, \bibinfo{person}{Adrian Dabrowski},
  \bibinfo{person}{David Gens}, \bibinfo{person}{Yeoul Na},
  \bibinfo{person}{Stijn Volckaert}, \bibinfo{person}{Cristiano Giuffrida},
  \bibinfo{person}{Herbert Bos}, {and} \bibinfo{person}{Michael Franz}.}
  \bibinfo{year}{2020}\natexlab{}.
\newblock \showarticletitle{{BinRec}: Dynamic Binary Lifting and
  Recompilation}. In \bibinfo{booktitle}{\emph{Proceedings of the Fifteenth
  European Conference on Computer Systems}} \emph{(\bibinfo{series}{EuroSys
  ‘20})}. \bibinfo{publisher}{Association for Computing Machinery}, Article
  \bibinfo{articleno}{36}.
\newblock
\href{https://doi.org/10.1145/3342195.3387550}{doi:\nolinkurl{10.1145/3342195.3387550}}


\bibitem[Amar et~al\mbox{.}(2023)]%
        {cheriot23}
\bibfield{author}{\bibinfo{person}{Saar Amar}, \bibinfo{person}{David
  Chisnall}, \bibinfo{person}{Tony Chen}, \bibinfo{person}{Nathaniel~Wesley
  Filardo}, \bibinfo{person}{Ben Laurie}, \bibinfo{person}{Kunyan Liu},
  \bibinfo{person}{Robert Norton}, \bibinfo{person}{Simon~W. Moore},
  \bibinfo{person}{Yucong Tao}, \bibinfo{person}{Robert N.~M. Watson}, {and}
  \bibinfo{person}{Hongyan Xia}.} \bibinfo{year}{2023}\natexlab{}.
\newblock \showarticletitle{{CHERIoT}: Complete Memory Safety for Embedded
  Devices}. In \bibinfo{booktitle}{\emph{56th Annual IEEE/ACM International
  Symposium on Microarchitecture (MICRO '23)}}. \bibinfo{publisher}{ACM}.
\newblock
\href{https://doi.org/10.1145/3613424.3614266}{doi:\nolinkurl{10.1145/3613424.3614266}}


\bibitem[Anand et~al\mbox{.}(2013)]%
        {secondwrite}
\bibfield{author}{\bibinfo{person}{Kapil Anand}, \bibinfo{person}{Matthew
  Smithson}, \bibinfo{person}{Khaled Elwazeer}, \bibinfo{person}{Aparna Kotha},
  \bibinfo{person}{Jim Gruen}, \bibinfo{person}{Nathan Giles}, {and}
  \bibinfo{person}{Rajeev Barua}.} \bibinfo{year}{2013}\natexlab{}.
\newblock \showarticletitle{A Compiler-Level Intermediate Representation Based
  Binary Analysis and Rewriting System}. In
  \bibinfo{booktitle}{\emph{Proceedings of the 8th ACM European Conference on
  Computer Systems}} \emph{(\bibinfo{series}{EuroSys '13})}.
  \bibinfo{publisher}{Association for Computing Machinery},
  \bibinfo{address}{New York, NY, USA}, \bibinfo{pages}{295--308}.
\newblock
\href{https://doi.org/10.1145/2465351.2465380}{doi:\nolinkurl{10.1145/2465351.2465380}}


\bibitem[{Apple Inc.}(2020)]%
        {rosetta2}
\bibfield{author}{\bibinfo{person}{{Apple Inc.}}}
  \bibinfo{year}{2020}\natexlab{}.
\newblock \bibinfo{title}{About the {Rosetta} Translation Environment}.
\newblock
  \bibinfo{howpublished}{\url{https://developer.apple.com/documentation/apple-silicon/about-the-rosetta-translation-environment}}.
\newblock
\shownote{Apple Developer Documentation}.
\newblock


\bibitem[{Apple Inc.}(2024)]%
        {apple-rosetta-tso}
\bibfield{author}{\bibinfo{person}{{Apple Inc.}}}
  \bibinfo{year}{2024}\natexlab{}.
\newblock \bibinfo{title}{Accelerating the performance of {Rosetta}}.
\newblock \bibinfo{howpublished}{Apple Developer Documentation}.
\newblock
\urldef\tempurl%
\url{https://developer.apple.com/documentation/virtualization/accelerating-the-performance-of-rosetta}
\showURL{%
Retrieved September 8, 2026 from \tempurl}


\bibitem[{Arm Limited}(2019)]%
        {armmte19}
\bibfield{author}{\bibinfo{person}{{Arm Limited}}.}
  \bibinfo{year}{2019}\natexlab{}.
\newblock \bibinfo{booktitle}{\emph{Memory Tagging Extension: Enhancing Memory
  Safety Through Architecture}}.
\newblock \bibinfo{type}{{T}echnical {R}eport}. \bibinfo{institution}{Arm
  Limited}.
\newblock


\bibitem[Balakrishnan and Reps(2004)]%
        {balakrishnan-reps}
\bibfield{author}{\bibinfo{person}{Gogul Balakrishnan} {and}
  \bibinfo{person}{Thomas Reps}.} \bibinfo{year}{2004}\natexlab{}.
\newblock \showarticletitle{Analyzing Memory Accesses in x86 Executables}. In
  \bibinfo{booktitle}{\emph{Compiler Construction}}.
  \bibinfo{publisher}{Springer Berlin Heidelberg}, \bibinfo{pages}{5--23}.
\newblock


\bibitem[Bauman et~al\mbox{.}(2018)]%
        {bauman18superset}
\bibfield{author}{\bibinfo{person}{Erick Bauman}, \bibinfo{person}{Zhiqiang
  Lin}, {and} \bibinfo{person}{Kevin~W. Hamlen}.}
  \bibinfo{year}{2018}\natexlab{}.
\newblock \showarticletitle{Superset Disassembly: Statically Rewriting x86
  Binaries Without Heuristics}. In \bibinfo{booktitle}{\emph{Proceedings of the
  25th Network and Distributed System Security Symposium}}
  \emph{(\bibinfo{series}{NDSS '18})}.
\newblock
\urldef\tempurl%
\url{https://personal.utdallas.edu/~hamlen/bauman18ndss.pdf}
\showURL{%
\tempurl}


\bibitem[Bellard(2005)]%
        {QEMU}
\bibfield{author}{\bibinfo{person}{Fabrice Bellard}.}
  \bibinfo{year}{2005}\natexlab{}.
\newblock \showarticletitle{QEMU, a fast and portable dynamic translator}. In
  \bibinfo{booktitle}{\emph{Proceedings of the Annual Conference on USENIX
  Annual Technical Conference}} (Anaheim, CA) \emph{(\bibinfo{series}{ATEC
  '05})}. \bibinfo{publisher}{USENIX Association}, \bibinfo{address}{USA},
  \bibinfo{pages}{41}.
\newblock


\bibitem[Biondo et~al\mbox{.}(2018)]%
        {cfg_bypass}
\bibfield{author}{\bibinfo{person}{Andrea Biondo}, \bibinfo{person}{Mauro
  Conti}, {and} \bibinfo{person}{Daniele Lain}.}
  \bibinfo{year}{2018}\natexlab{}.
\newblock \showarticletitle{Back to the Epilogue: Evading Control Flow Guard
  with Return-Oriented Programming}. In \bibinfo{booktitle}{\emph{Proceedings
  of the 25th Annual Network and Distributed System Security Symposium}}
  \emph{(\bibinfo{series}{NDSS ‘18})}. \bibinfo{publisher}{Internet Society}.
\newblock


\bibitem[Boland and Black(2012)]%
        {juliet}
\bibfield{author}{\bibinfo{person}{Tim Boland} {and} \bibinfo{person}{Paul~E.
  Black}.} \bibinfo{year}{2012}\natexlab{}.
\newblock \showarticletitle{{Juliet} 1.1 {C/C++} and {Java} Test Suite}.
\newblock \bibinfo{journal}{\emph{Computer}} \bibinfo{volume}{45},
  \bibinfo{number}{10} (\bibinfo{year}{2012}), \bibinfo{pages}{88--90}.
\newblock
\href{https://doi.org/10.1109/MC.2012.345}{doi:\nolinkurl{10.1109/MC.2012.345}}


\bibitem[Carlini and Wagner(2014)]%
        {rop_revival}
\bibfield{author}{\bibinfo{person}{Nicholas Carlini} {and}
  \bibinfo{person}{David Wagner}.} \bibinfo{year}{2014}\natexlab{}.
\newblock \showarticletitle{{ROP} is Still Dangerous: Breaking Modern
  Defenses}. In \bibinfo{booktitle}{\emph{Proceedings of the 23rd USENIX
  Conference on Security Symposium}} \emph{(\bibinfo{series}{USENIX Security
  ‘14})}. \bibinfo{publisher}{USENIX Association}, \bibinfo{pages}{385--399}.
\newblock


\bibitem[Chen(2025)]%
        {cherilite25}
\bibfield{author}{\bibinfo{person}{Tony Chen}.}
  \bibinfo{year}{2025}\natexlab{}.
\newblock \bibinfo{booktitle}{\emph{{CHERI-Lite} for Memory Safety Exploit
  Mitigation}}.
\newblock \bibinfo{type}{{T}echnical {R}eport} MSR-TR-2025-52.
  \bibinfo{institution}{Microsoft Research}.
\newblock


\bibitem[Chisnall et~al\mbox{.}(2015)]%
        {beyondpdp11}
\bibfield{author}{\bibinfo{person}{David Chisnall}, \bibinfo{person}{Colin
  Rothwell}, \bibinfo{person}{Robert N.~M. Watson}, \bibinfo{person}{Jonathan
  Woodruff}, \bibinfo{person}{Munraj Vadera}, \bibinfo{person}{Simon~W. Moore},
  \bibinfo{person}{Michael Roe}, \bibinfo{person}{Brooks Davis}, {and}
  \bibinfo{person}{Peter~G. Neumann}.} \bibinfo{year}{2015}\natexlab{}.
\newblock \showarticletitle{Beyond the {PDP}-11: Architectural Support for a
  Memory-Safe {C} Abstract Machine}. In \bibinfo{booktitle}{\emph{Proceedings
  of the Twentieth International Conference on Architectural Support for
  Programming Languages and Operating Systems}} (Istanbul, Turkey)
  \emph{(\bibinfo{series}{ASPLOS '15})}. \bibinfo{publisher}{Association for
  Computing Machinery}, \bibinfo{address}{New York, NY, USA},
  \bibinfo{pages}{117--130}.
\newblock
\href{https://doi.org/10.1145/2694344.2694367}{doi:\nolinkurl{10.1145/2694344.2694367}}


\bibitem[Corbet(2024)]%
        {corbet2024tso}
\bibfield{author}{\bibinfo{person}{Jonathan Corbet}.}
  \bibinfo{year}{2024}\natexlab{}.
\newblock \bibinfo{title}{Support for the {TSO} memory model on {Arm} {CPUs}}.
\newblock \bibinfo{howpublished}{LWN.net}.
\newblock
\urldef\tempurl%
\url{https://lwn.net/Articles/970907/}
\showURL{%
Retrieved September 8, 2026 from \tempurl}


\bibitem[Davis et~al\mbox{.}(2019)]%
        {cheriabi}
\bibfield{author}{\bibinfo{person}{Brooks Davis}, \bibinfo{person}{Robert N.~M.
  Watson}, \bibinfo{person}{Alexander Richardson}, \bibinfo{person}{Peter~G.
  Neumann}, \bibinfo{person}{Simon~W. Moore}, \bibinfo{person}{John Baldwin},
  \bibinfo{person}{David Chisnall}, \bibinfo{person}{Jessica Clarke},
  \bibinfo{person}{Nathaniel~Wesley Filardo}, \bibinfo{person}{Khilan Gudka},
  \bibinfo{person}{Alexandre Joannou}, \bibinfo{person}{Ben Laurie},
  \bibinfo{person}{A.~Theodore Markettos}, \bibinfo{person}{Steven~J. Murdoch},
  \bibinfo{person}{Robert Norton}, \bibinfo{person}{Michael Roe},
  \bibinfo{person}{Stacey Son}, \bibinfo{person}{Peter Sewell},
  \bibinfo{person}{Stacey Sheratt}, {and} \bibinfo{person}{Jonathan Woodruff}.}
  \bibinfo{year}{2019}\natexlab{}.
\newblock \showarticletitle{{CheriABI}: Enforcing Valid Pointer Provenance and
  Minimizing Pointer Privilege in the {POSIX} C Run-time Environment}. In
  \bibinfo{booktitle}{\emph{Proceedings of the Twenty-Fourth International
  Conference on Architectural Support for Programming Languages and Operating
  Systems}} \emph{(\bibinfo{series}{ASPLOS ‘19})}.
  \bibinfo{publisher}{Association for Computing Machinery},
  \bibinfo{pages}{379--393}.
\newblock
\href{https://doi.org/10.1145/3297858.3304061}{doi:\nolinkurl{10.1145/3297858.3304061}}


\bibitem[Di~Federico et~al\mbox{.}(2017)]%
        {revng17}
\bibfield{author}{\bibinfo{person}{Alessandro Di~Federico},
  \bibinfo{person}{Mathias Payer}, {and} \bibinfo{person}{Giovanni Agosta}.}
  \bibinfo{year}{2017}\natexlab{}.
\newblock \showarticletitle{rev.ng: a Unified Binary Analysis Framework to
  Recover {CFG}s and Function Boundaries}. In
  \bibinfo{booktitle}{\emph{Proceedings of the 26th International Conference on
  Compiler Construction}} \emph{(\bibinfo{series}{CC '17})}.
  \bibinfo{pages}{131--141}.
\newblock
\href{https://doi.org/10.1145/3033019.3033028}{doi:\nolinkurl{10.1145/3033019.3033028}}


\bibitem[Dinaburg and Ruef(2014)]%
        {mcsema}
\bibfield{author}{\bibinfo{person}{Artem Dinaburg} {and}
  \bibinfo{person}{Andrew Ruef}.} \bibinfo{year}{2014}\natexlab{}.
\newblock \showarticletitle{{McSema}: Static Translation of x86 Instructions to
  {LLVM}}. In \bibinfo{booktitle}{\emph{ReCon 2014}}.
\newblock


\bibitem[Emre et~al\mbox{.}(2021)]%
        {laertes}
\bibfield{author}{\bibinfo{person}{Mehmet Emre}, \bibinfo{person}{Ryan
  Schroeder}, \bibinfo{person}{Kyle Dewey}, {and} \bibinfo{person}{Ben
  Hardekopf}.} \bibinfo{year}{2021}\natexlab{}.
\newblock \showarticletitle{Translating {C} to Safer {Rust}}.
\newblock \bibinfo{journal}{\emph{Proc. ACM Program. Lang.}}
  \bibinfo{volume}{5}, \bibinfo{number}{OOPSLA}, Article
  \bibinfo{articleno}{121} (\bibinfo{year}{2021}).
\newblock
\href{https://doi.org/10.1145/3485498}{doi:\nolinkurl{10.1145/3485498}}


\bibitem[Faily et~al\mbox{.}(2025)]%
        {bitingcheri25}
\bibfield{author}{\bibinfo{person}{Shamal Faily}, \bibinfo{person}{Simon
  Parkin}, {and} \bibinfo{person}{Awais Rashid}.}
  \bibinfo{year}{2025}\natexlab{}.
\newblock \showarticletitle{Biting the {CHERI} Bullet: Blockers, Enablers and
  Security Implications of {CHERI} in Defence}. In
  \bibinfo{booktitle}{\emph{Proceedings of the NATO STO Symposium on
  Information Management and Communication in Military Organizations
  (ICMCIS)}}.
\newblock
\shownote{Also available as arXiv:2504.17904}.
\newblock


\bibitem[G\"{o}kta\c{s} et~al\mbox{.}(2014)]%
        {cfigadgets}
\bibfield{author}{\bibinfo{person}{Enes G\"{o}kta\c{s}}, \bibinfo{person}{Elias
  Athanasopoulos}, \bibinfo{person}{Herbert Bos}, {and}
  \bibinfo{person}{Georgios Portokalidis}.} \bibinfo{year}{2014}\natexlab{}.
\newblock \showarticletitle{Out of Control: Overcoming Control-Flow Integrity}.
  In \bibinfo{booktitle}{\emph{2014 IEEE Symposium on Security and Privacy}}
  \emph{(\bibinfo{series}{IEEE S\&P ‘14})}. \bibinfo{publisher}{IEEE},
  \bibinfo{pages}{575--589}.
\newblock
\href{https://doi.org/10.1109/SP.2014.43}{doi:\nolinkurl{10.1109/SP.2014.43}}


\bibitem[Gouicem et~al\mbox{.}(2023)]%
        {risotto}
\bibfield{author}{\bibinfo{person}{Redha Gouicem}, \bibinfo{person}{Dennis
  Sprokholt}, \bibinfo{person}{Jasper Ruehl}, \bibinfo{person}{Rodrigo C.~O.
  Rocha}, \bibinfo{person}{Tom Spink}, \bibinfo{person}{Soham Chakraborty},
  {and} \bibinfo{person}{Pramod Bhatotia}.} \bibinfo{year}{2023}\natexlab{}.
\newblock \showarticletitle{Risotto: A Dynamic Binary Translator for Weak
  Memory Model Architectures}. In \bibinfo{booktitle}{\emph{Proceedings of the
  28th ACM International Conference on Architectural Support for Programming
  Languages and Operating Systems, Volume 1}} (Vancouver, BC, Canada)
  \emph{(\bibinfo{series}{ASPLOS 2023})}. \bibinfo{publisher}{Association for
  Computing Machinery}, \bibinfo{address}{New York, NY, USA},
  \bibinfo{pages}{107–122}.
\newblock
\showISBNx{9781450399159}
\href{https://doi.org/10.1145/3567955.3567962}{doi:\nolinkurl{10.1145/3567955.3567962}}


\bibitem[Huang et~al\mbox{.}(2026)]%
        {mirrorball}
\bibfield{author}{\bibinfo{person}{Tianjiao Huang}, \bibinfo{person}{Po-An
  Chen}, \bibinfo{person}{Nick Baron}, {and} \bibinfo{person}{Michael Franz}.}
  \bibinfo{year}{2026}\natexlab{}.
\newblock \bibinfo{title}{No Bit Left Behind: Using Brute-Force Lifting to
  Achieve Fully Static Binary Recompilation}.
\newblock
\showeprint[arxiv]{2609.16423}
\urldef\tempurl%
\url{https://arxiv.org/abs/2609.16423}
\showURL{%
\tempurl}


\bibitem[{Immunant, Inc.}(2018)]%
        {c2rust}
\bibfield{author}{\bibinfo{person}{{Immunant, Inc.}}}
  \bibinfo{year}{2018}\natexlab{}.
\newblock \bibinfo{title}{{C2Rust}: Migrate {C} Code to {Rust}}.
\newblock \bibinfo{howpublished}{Open-source project, developed with DARPA
  support. \url{https://github.com/immunant/c2rust}}.
\newblock


\bibitem[{Intel Corporation}(2020)]%
        {cet}
\bibfield{author}{\bibinfo{person}{{Intel Corporation}}.}
  \bibinfo{year}{2020}\natexlab{}.
\newblock \bibinfo{booktitle}{\emph{Control-Flow Enforcement Technology
  Specification}}.
\newblock \bibinfo{type}{Architecture Instruction Set Extensions and Future
  Features Programming Reference}. \bibinfo{institution}{Intel Corporation}.
\newblock
\shownote{Intel document 319433-041}.
\newblock


\bibitem[Kim et~al\mbox{.}(2025)]%
        {tiktag24}
\bibfield{author}{\bibinfo{person}{Juhee Kim}, \bibinfo{person}{Jinbum Park},
  \bibinfo{person}{Sihyeon Roh}, \bibinfo{person}{Jaeyoung Chung},
  \bibinfo{person}{Youngjoo Lee}, \bibinfo{person}{Taesoo Kim}, {and}
  \bibinfo{person}{Byoungyoung Lee}.} \bibinfo{year}{2025}\natexlab{}.
\newblock \showarticletitle{{TikTag}: Breaking {ARM}'s Memory Tagging Extension
  with Speculative Execution}. In \bibinfo{booktitle}{\emph{2025 IEEE Symposium
  on Security and Privacy (SP)}}. \bibinfo{publisher}{IEEE}.
\newblock
\shownote{Also available as arXiv:2406.08719}.
\newblock


\bibitem[Kurd(2025)]%
        {cherialliance_standardisation25}
\bibfield{author}{\bibinfo{person}{Tariq Kurd}.}
  \bibinfo{year}{2025}\natexlab{}.
\newblock \bibinfo{title}{Let's Make a Standard for {CHERI-RISC-V}: To Make
  Memory Safety Available for {IoT} to Application Cores to Server Cores}.
\newblock \bibinfo{howpublished}{{CHERI} Alliance presentation, {RISC-V}
  International (RVI) Summit, Tokyo.
  \url{https://cheri-alliance.org/wp-content/uploads/2025/03/20250226-RVI-Tokyo-Tariq-Kurd-CHERI-Standardisation.pdf}}.
\newblock


\bibitem[Landi(1992)]%
        {landi92}
\bibfield{author}{\bibinfo{person}{William Landi}.}
  \bibinfo{year}{1992}\natexlab{}.
\newblock \showarticletitle{Undecidability of Static Analysis}.
\newblock \bibinfo{journal}{\emph{ACM Letters on Programming Languages and
  Systems}} \bibinfo{volume}{1}, \bibinfo{number}{4} (\bibinfo{year}{1992}),
  \bibinfo{pages}{323--337}.
\newblock
\href{https://doi.org/10.1145/161494.161501}{doi:\nolinkurl{10.1145/161494.161501}}


\bibitem[Lee et~al\mbox{.}(2011)]%
        {tie}
\bibfield{author}{\bibinfo{person}{Jonghyup Lee}, \bibinfo{person}{Thanassis
  Avgerinos}, {and} \bibinfo{person}{David Brumley}.}
  \bibinfo{year}{2011}\natexlab{}.
\newblock \showarticletitle{{TIE}: Principled Reverse Engineering of Types in
  Binary Programs}. In \bibinfo{booktitle}{\emph{Proceedings of the 18th Annual
  Network and Distributed System Security Symposium}}
  \emph{(\bibinfo{series}{NDSS ‘11})}.
\newblock


\bibitem[Liljestrand et~al\mbox{.}(2019)]%
        {pac}
\bibfield{author}{\bibinfo{person}{Hans Liljestrand}, \bibinfo{person}{Thomas
  Nyman}, \bibinfo{person}{Kui Wang}, \bibinfo{person}{Carlos~Chinea Perez},
  \bibinfo{person}{Jan-Erik Ekberg}, {and} \bibinfo{person}{N. Asokan}.}
  \bibinfo{year}{2019}\natexlab{}.
\newblock \showarticletitle{{PAC} it up: Towards Pointer Integrity Using {ARM}
  Pointer Authentication}. In \bibinfo{booktitle}{\emph{28th USENIX Security
  Symposium}} \emph{(\bibinfo{series}{USENIX Security ‘19})}.
  \bibinfo{publisher}{USENIX Association}, \bibinfo{pages}{177--194}.
\newblock


\bibitem[Liu et~al\mbox{.}(2022)]%
        {sok}
\bibfield{author}{\bibinfo{person}{Zhibo Liu}, \bibinfo{person}{Yuanyuan Yuan},
  \bibinfo{person}{Shuai Wang}, {and} \bibinfo{person}{Yuyan Bao}.}
  \bibinfo{year}{2022}\natexlab{}.
\newblock \showarticletitle{SoK: Demystifying Binary Lifters Through the Lens
  of Downstream Applications}. In \bibinfo{booktitle}{\emph{2022 IEEE Symposium
  on Security and Privacy (SP)}}. \bibinfo{pages}{1100--1119}.
\newblock
\href{https://doi.org/10.1109/SP46214.2022.9833799}{doi:\nolinkurl{10.1109/SP46214.2022.9833799}}


\bibitem[Nagarakatte et~al\mbox{.}(2009)]%
        {softbound}
\bibfield{author}{\bibinfo{person}{Santosh Nagarakatte},
  \bibinfo{person}{Jianzhou Zhao}, \bibinfo{person}{Milo~M.K. Martin}, {and}
  \bibinfo{person}{Steve Zdancewic}.} \bibinfo{year}{2009}\natexlab{}.
\newblock \showarticletitle{{SoftBound}: Highly Compatible and Complete Spatial
  Memory Safety for C}. In \bibinfo{booktitle}{\emph{Proceedings of the 30th
  ACM SIGPLAN Conference on Programming Language Design and Implementation}}
  \emph{(\bibinfo{series}{PLDI ‘09})}. \bibinfo{publisher}{Association for
  Computing Machinery}, \bibinfo{pages}{245--258}.
\newblock
\href{https://doi.org/10.1145/1542476.1542504}{doi:\nolinkurl{10.1145/1542476.1542504}}


\bibitem[Necula et~al\mbox{.}(2002)]%
        {ccured}
\bibfield{author}{\bibinfo{person}{George~C. Necula}, \bibinfo{person}{Scott
  McPeak}, {and} \bibinfo{person}{Westley Weimer}.}
  \bibinfo{year}{2002}\natexlab{}.
\newblock \showarticletitle{{CCured}: Type-safe Retrofitting of Legacy Code}.
  In \bibinfo{booktitle}{\emph{Proceedings of the 29th ACM SIGPLAN-SIGACT
  Symposium on Principles of Programming Languages}}
  \emph{(\bibinfo{series}{POPL ‘02})}. \bibinfo{publisher}{Association for
  Computing Machinery}, \bibinfo{pages}{128--139}.
\newblock
\href{https://doi.org/10.1145/503272.503286}{doi:\nolinkurl{10.1145/503272.503286}}


\bibitem[Ramalingam(1994)]%
        {ramalingam94}
\bibfield{author}{\bibinfo{person}{G. Ramalingam}.}
  \bibinfo{year}{1994}\natexlab{}.
\newblock \showarticletitle{The Undecidability of Aliasing}.
\newblock \bibinfo{journal}{\emph{ACM Transactions on Programming Languages and
  Systems}} \bibinfo{volume}{16}, \bibinfo{number}{5} (\bibinfo{year}{1994}),
  \bibinfo{pages}{1467--1471}.
\newblock
\href{https://doi.org/10.1145/186025.186041}{doi:\nolinkurl{10.1145/186025.186041}}


\bibitem[Ravichandran et~al\mbox{.}(2022)]%
        {pacman22}
\bibfield{author}{\bibinfo{person}{Joseph Ravichandran},
  \bibinfo{person}{Weon~Taek Na}, \bibinfo{person}{Jay Lang}, {and}
  \bibinfo{person}{Mengjia Yan}.} \bibinfo{year}{2022}\natexlab{}.
\newblock \showarticletitle{{PACMAN}: Attacking {ARM} Pointer Authentication
  with Speculative Execution}. In \bibinfo{booktitle}{\emph{Proceedings of the
  49th Annual International Symposium on Computer Architecture (ISCA)}}.
  \bibinfo{publisher}{ACM}, \bibinfo{pages}{685--698}.
\newblock
\href{https://doi.org/10.1145/3470496.3527429}{doi:\nolinkurl{10.1145/3470496.3527429}}


\bibitem[Reimers et~al\mbox{.}(2026)]%
        {arancini2026}
\bibfield{author}{\bibinfo{person}{Sebastian Reimers}, \bibinfo{person}{Dennis
  Sprokholt}, \bibinfo{person}{Martin Fink}, \bibinfo{person}{Theofilos
  Augoustis}, \bibinfo{person}{Simon Kammermeier}, \bibinfo{person}{Rodrigo
  C.~O. Rocha}, \bibinfo{person}{Tom Spink}, \bibinfo{person}{Redha Gouicem},
  \bibinfo{person}{Soham Chakraborty}, {and} \bibinfo{person}{Pramod
  Bhatotia}.} \bibinfo{year}{2026}\natexlab{}.
\newblock \showarticletitle{Arancini: A Hybrid Binary Translator for Weak
  Memory Model Architectures}. In \bibinfo{booktitle}{\emph{Proceedings of the
  31st ACM International Conference on Architectural Support for Programming
  Languages and Operating Systems, Volume 2}} (USA)
  \emph{(\bibinfo{series}{ASPLOS '26})}. \bibinfo{publisher}{Association for
  Computing Machinery}, \bibinfo{address}{New York, NY, USA},
  \bibinfo{pages}{157–174}.
\newblock
\showISBNx{9798400723599}
\href{https://doi.org/10.1145/3779212.3790127}{doi:\nolinkurl{10.1145/3779212.3790127}}


\bibitem[{RISC-V International}(2026)]%
        {ztso}
\bibfield{author}{\bibinfo{person}{{RISC-V International}}.}
  \bibinfo{year}{2026}\natexlab{}.
\newblock \bibinfo{title}{{Ztso Extension for Total Store Ordering, Version
  1.0}}.
\newblock \bibinfo{howpublished}{Apple Developer Documentation}.
\newblock
\urldef\tempurl%
\url{https://docs.riscv.org/reference/isa/v20260120/unpriv/ztso-st-ext.html}
\showURL{%
Retrieved September 22, 2026 from \tempurl}


\bibitem[Rocha et~al\mbox{.}(2022)]%
        {lasagne}
\bibfield{author}{\bibinfo{person}{Rodrigo C.~O. Rocha},
  \bibinfo{person}{Dennis Sprokholt}, \bibinfo{person}{Martin Fink},
  \bibinfo{person}{Redha Gouicem}, \bibinfo{person}{Tom Spink},
  \bibinfo{person}{Soham Chakraborty}, {and} \bibinfo{person}{Pramod
  Bhatotia}.} \bibinfo{year}{2022}\natexlab{}.
\newblock \showarticletitle{Lasagne: a static binary translator for weak memory
  model architectures}. In \bibinfo{booktitle}{\emph{Proceedings of the 43rd
  ACM SIGPLAN International Conference on Programming Language Design and
  Implementation}} (San Diego, CA, USA) \emph{(\bibinfo{series}{PLDI 2022})}.
  \bibinfo{publisher}{Association for Computing Machinery},
  \bibinfo{address}{New York, NY, USA}, \bibinfo{pages}{888–902}.
\newblock
\showISBNx{9781450392655}
\href{https://doi.org/10.1145/3519939.3523719}{doi:\nolinkurl{10.1145/3519939.3523719}}


\bibitem[Schuster et~al\mbox{.}(2015)]%
        {coop}
\bibfield{author}{\bibinfo{person}{Felix Schuster}, \bibinfo{person}{Thomas
  Tendyck}, \bibinfo{person}{Christopher Liebchen}, \bibinfo{person}{Lucas
  Davi}, \bibinfo{person}{Ahmad-Reza Sadeghi}, {and} \bibinfo{person}{Thorsten
  Holz}.} \bibinfo{year}{2015}\natexlab{}.
\newblock \showarticletitle{Counterfeit Object-Oriented Programming: On the
  Difficulty of Preventing Code Reuse Attacks in {C++} Applications}. In
  \bibinfo{booktitle}{\emph{2015 IEEE Symposium on Security and Privacy}}
  \emph{(\bibinfo{series}{IEEE S\&P ‘15})}. \bibinfo{publisher}{IEEE},
  \bibinfo{pages}{745--762}.
\newblock
\href{https://doi.org/10.1109/SP.2015.52}{doi:\nolinkurl{10.1109/SP.2015.52}}


\bibitem[Serebryany et~al\mbox{.}(2012)]%
        {asan}
\bibfield{author}{\bibinfo{person}{Konstantin Serebryany},
  \bibinfo{person}{Derek Bruening}, \bibinfo{person}{Alexander Potapenko},
  {and} \bibinfo{person}{Dmitriy Vyukov}.} \bibinfo{year}{2012}\natexlab{}.
\newblock \showarticletitle{{AddressSanitizer}: A Fast Address Sanity Checker}.
  In \bibinfo{booktitle}{\emph{Proceedings of the 2012 USENIX Annual Technical
  Conference}} \emph{(\bibinfo{series}{USENIX ATC ‘12})}.
  \bibinfo{publisher}{USENIX Association}, \bibinfo{pages}{309--318}.
\newblock


\bibitem[Tan et~al\mbox{.}(2026)]%
        {TanEmulation}
\bibfield{author}{\bibinfo{person}{Xiongchuan Tan}, \bibinfo{person}{Yang Liu},
  \bibinfo{person}{Sebastien Chevalier}, \bibinfo{person}{Yangyu Chen},
  \bibinfo{person}{Xiaoyi Liu}, {and} \bibinfo{person}{Haohuan Fu}.}
  \bibinfo{year}{2026}\natexlab{}.
\newblock \showarticletitle{Practical and Efficient x86-64 Emulation on
  RISC-V}. In \bibinfo{booktitle}{\emph{Proceedings of the 21st European
  Conference on Computer Systems}} (McEwan Hall/The University of Edinburgh,
  Edinburgh, Scotland UK) \emph{(\bibinfo{series}{EUROSYS '26})}.
  \bibinfo{publisher}{Association for Computing Machinery},
  \bibinfo{address}{New York, NY, USA}, \bibinfo{pages}{192–207}.
\newblock
\showISBNx{9798400722127}
\href{https://doi.org/10.1145/3767295.3803574}{doi:\nolinkurl{10.1145/3767295.3803574}}


\bibitem[Tice et~al\mbox{.}(2014)]%
        {cficlang}
\bibfield{author}{\bibinfo{person}{Caroline Tice}, \bibinfo{person}{Tom
  Roeder}, \bibinfo{person}{Peter Collingbourne}, \bibinfo{person}{Stephen
  Checkoway}, \bibinfo{person}{\'{U}lfar Erlingsson}, \bibinfo{person}{Luis
  Lozano}, {and} \bibinfo{person}{Geoff Pike}.}
  \bibinfo{year}{2014}\natexlab{}.
\newblock \showarticletitle{Enforcing Forward-Edge Control-Flow Integrity in
  {GCC} \& {LLVM}}. In \bibinfo{booktitle}{\emph{Proceedings of the 23rd USENIX
  Security Symposium}} \emph{(\bibinfo{series}{USENIX Security ‘14})}.
  \bibinfo{publisher}{USENIX Association}, \bibinfo{pages}{941--955}.
\newblock


\bibitem[{Trail of Bits and lifting-bits contributors}(2026)]%
        {mcsema_repo}
\bibfield{author}{\bibinfo{person}{{Trail of Bits and lifting-bits
  contributors}}.} \bibinfo{year}{2026}\natexlab{}.
\newblock \bibinfo{title}{{mcsema}: Framework for Lifting {x86}, {amd64},
  {aarch64}, {sparc32}, and {sparc64} Program Binaries to {LLVM} Bitcode}.
\newblock \bibinfo{howpublished}{Open-source project.
  \url{https://github.com/lifting-bits/mcsema}}.
\newblock
\shownote{GitHub repository, accessed 2026}.
\newblock


\bibitem[{University of Cambridge} and {SRI International}(2024)]%
        {cheribsd}
\bibfield{author}{\bibinfo{person}{{University of Cambridge}} {and}
  \bibinfo{person}{{SRI International}}.} \bibinfo{year}{2024}\natexlab{}.
\newblock \bibinfo{title}{{CheriBSD}: An Open-Source {CHERI}-Enabled {FreeBSD}
  Operating System}.
\newblock \bibinfo{howpublished}{\url{https://www.cheribsd.org/}}.
\newblock


\bibitem[Watson et~al\mbox{.}(2015)]%
        {cheri}
\bibfield{author}{\bibinfo{person}{Robert~N.M. Watson},
  \bibinfo{person}{Jonathan Woodruff}, \bibinfo{person}{Peter~G. Neumann},
  \bibinfo{person}{Simon~W. Moore}, \bibinfo{person}{Jonathan Anderson},
  \bibinfo{person}{David Chisnall}, \bibinfo{person}{Nirav Dave},
  \bibinfo{person}{Brooks Davis}, \bibinfo{person}{Khilan Gudka},
  \bibinfo{person}{Ben Laurie}, \bibinfo{person}{Steven~J. Murdoch},
  \bibinfo{person}{Robert Norton}, \bibinfo{person}{Michael Roe},
  \bibinfo{person}{Stacey Son}, {and} \bibinfo{person}{Munraj Vadera}.}
  \bibinfo{year}{2015}\natexlab{}.
\newblock \showarticletitle{{CHERI}: A Hybrid Capability-System Architecture
  for Scalable Software Compartmentalization}. In
  \bibinfo{booktitle}{\emph{2015 IEEE Symposium on Security and Privacy (SP)}}
  \emph{(\bibinfo{series}{IEEE S\&P ‘15})}. \bibinfo{pages}{20--37}.
\newblock
\href{https://doi.org/10.1109/SP.2015.9}{doi:\nolinkurl{10.1109/SP.2015.9}}


\bibitem[Watson et~al\mbox{.}(2023)]%
        {cheriv9}
\bibfield{author}{\bibinfo{person}{Robert N.~M. Watson},
  \bibinfo{person}{Peter~G. Neumann}, \bibinfo{person}{Jonathan Woodruff},
  \bibinfo{person}{Michael Roe}, \bibinfo{person}{Hesham Almatary},
  \bibinfo{person}{Jonathan Anderson}, \bibinfo{person}{John Baldwin},
  \bibinfo{person}{Graeme Barnes}, \bibinfo{person}{David Chisnall},
  \bibinfo{person}{Jessica Clarke}, \bibinfo{person}{Brooks Davis},
  \bibinfo{person}{Nathaniel~Wesley Filardo}, \bibinfo{person}{Richard
  Grisenthwaite}, \bibinfo{person}{Alexandre Joannou}, \bibinfo{person}{Ben
  Laurie}, \bibinfo{person}{A.~Theodore Markettos}, \bibinfo{person}{Simon~W.
  Moore}, \bibinfo{person}{Steven~J. Murdoch}, \bibinfo{person}{Kyndylan
  Napierala}, \bibinfo{person}{Robert Norton}, \bibinfo{person}{Peter Sewell},
  \bibinfo{person}{Stacey Sheratt}, \bibinfo{person}{Konrad Tse}, {and}
  \bibinfo{person}{Robert Xia}.} \bibinfo{year}{2023}\natexlab{}.
\newblock \bibinfo{booktitle}{\emph{{CHERI ISAv9}: {CHERI} Instruction-Set
  Architecture, Version 9}}.
\newblock \bibinfo{type}{Technical Report} UCAM-CL-TR-987.
  \bibinfo{institution}{University of Cambridge, Computer Laboratory}.
\newblock


\bibitem[Wilander et~al\mbox{.}(2011)]%
        {ripe}
\bibfield{author}{\bibinfo{person}{John Wilander}, \bibinfo{person}{Nick
  Nikiforakis}, \bibinfo{person}{Yves Younan}, \bibinfo{person}{Mariam Kamkar},
  {and} \bibinfo{person}{Wouter Joosen}.} \bibinfo{year}{2011}\natexlab{}.
\newblock \showarticletitle{{RIPE}: Runtime Intrusion Prevention Evaluator}. In
  \bibinfo{booktitle}{\emph{Proceedings of the 27th Annual Computer Security
  Applications Conference}} \emph{(\bibinfo{series}{ACSAC '11})}.
  \bibinfo{publisher}{Association for Computing Machinery},
  \bibinfo{address}{New York, NY, USA}.
\newblock
\href{https://doi.org/10.1145/2076732.2076739}{doi:\nolinkurl{10.1145/2076732.2076739}}


\bibitem[Woodruff et~al\mbox{.}(2021)]%
        {morello}
\bibfield{author}{\bibinfo{person}{Jonathan Woodruff}, \bibinfo{person}{Paul
  Piggin}, \bibinfo{person}{Robert N.~M. Watson}, \bibinfo{person}{Alexandre
  Joannou}, \bibinfo{person}{A.~Theodore Markettos}, \bibinfo{person}{Jessica
  Mazzinghi}, \bibinfo{person}{Robert Norton}, \bibinfo{person}{Michael Roe},
  \bibinfo{person}{Peter Sheratt}, \bibinfo{person}{Simon~W. Moore}, {and}
  \bibinfo{person}{Peter~G. Neumann}.} \bibinfo{year}{2021}\natexlab{}.
\newblock \showarticletitle{Capability Hardware Enhanced {RISC} Instructions:
  {CHERI} Instruction-Set Architecture (Morello)}. In
  \bibinfo{booktitle}{\emph{Arm Morello Programme Technical Specification}}.
\newblock
\shownote{Arm document DDI 0606; see also
  \url{https://www.morello-project.org/}}.
\newblock


\bibitem[Wrenger et~al\mbox{.}(2023)]%
        {tosting}
\bibfield{author}{\bibinfo{person}{Lars Wrenger}, \bibinfo{person}{Dominik
  T{\"o}llner}, {and} \bibinfo{person}{Daniel Lohmann}.}
  \bibinfo{year}{2023}\natexlab{}.
\newblock \showarticletitle{TOSTING: Investigating Total Store Ordering on
  ARM}. In \bibinfo{booktitle}{\emph{Architecture of Computing Systems: 36th
  International Conference, ARCS 2023, Athens, Greece, June 13–15, 2023,
  Proceedings}} (Athens, Greece). \bibinfo{publisher}{Springer-Verlag},
  \bibinfo{address}{Berlin, Heidelberg}, \bibinfo{pages}{139–152}.
\newblock
\showISBNx{978-3-031-42784-8}
\href{https://doi.org/10.1007/978-3-031-42785-5_10}{doi:\nolinkurl{10.1007/978-3-031-42785-5_10}}


\end{thebibliography}

\end{document}